\documentclass[twocolumn]{aastex631}

\newcommand{\oiii}{[O\,III]}
\newcommand{\siii}{[S\,III]}
\newcommand{\neiii}{[Ne\,III]}
\newcommand{\rredt}[1]{{\color{green!50!black}#1}} 
\renewcommand{\rredt}[1]{#1}
\usepackage{graphicx}
\usepackage{float}
\usepackage{rotating}
\usepackage{animate} 
\newif\ifaasinteractive 
\aasinteractivefalse 
\usepackage{enumerate}
\usepackage{booktabs}
\usepackage{float}

\begin{document}

\title{Evolution in the UV-optical spectra of the Little Red Dots}

\author[0000-0003-1772-0023]{Thaisa Storchi-Bergmann}
\affiliation{Departamento de Astronomia, Instituto de Física, Universidade Federal do Rio Grande do Sul, 91501-970 Porto Alegre, RS, Brazil}

\author[0009-0008-5705-2908]{Suresh Parekh}
\affiliation{Departamento de Astronomia, Instituto de Física, Universidade Federal do Rio Grande do Sul, 
91501-970 Porto Alegre, RS, Brazil}

\author[0000-0002-1321-1320]{Rogério Riffel}
\affiliation{Departamento de Astronomia, Instituto de Física, Universidade Federal do Rio Grande do Sul, 
91501-970 Porto Alegre, RS, Brazil}

\author[0000-0001-7913-8878]{Bruna L. de Castro Araújo}
\affiliation{Departamento de Astronomia, Instituto de Física, Universidade Federal do Rio Grande do Sul, 
91501-970 Porto Alegre, RS, Brazil}

\author[0000-0003-3575-8316]{Augusto E. Lassen}
\affiliation{INAF- Osservatorio astronomico di Padova, Vicolo Osservatorio 5, I-35122 Padova, Italy}

\author[0000-0002-2272-366X]{Gabriel R. Hauschild-Roier}
\affiliation{Departamento de Astronomia, Instituto de Física, Universidade Federal do Rio Grande do Sul, 
91501-970 Porto Alegre, RS, Brazil}

\author{Pedro Cândeia}
\affiliation{Departamento de Astronomia, Instituto de Física, Universidade Federal do Rio Grande do Sul, 
91501-970 Porto Alegre, RS, Brazil}

\author[0000-0003-0483-3723]{Rogemar A. Riffel}
\affiliation{Departamento de F\'\i sica, Centro de Ci\^encias Naturais e Exatas, Universidade Federal de Santa Maria, 97105-900, RS, Brazil}




\begin{abstract}

We revisit rest-frame UV–optical PRISM/JWST spectra of 78 Little Red Dots (LRDs) from de Graaff et al. (2026) and group the spectra in bins B1--B5 according to the decreasing flux ratio F5500$_{\mathrm{N}}$ = F5500\AA / F3646\AA. We perform spectral synthesis of the mean continuum of each bin using three components: a Starburst (SB), a Black Hole Star (BH$^\star$) – represented by a blackbody with a Balmer break – and an AGN accretion disk, whose statistical significance is assessed with the Bayesian Information Criterion. The results of the synthesis, combined with decreasing incidence of absorptions in the broad lines and increased excitation of the narrow-line gas from B1 to B5, support an evolutionary sequence. (i) Bin B1 is dominated by the BH$^\star$, with a broad-line region at the borders of its envelope, surrounded by dense excited gas producing absorptions and a strong Balmer break; (ii) radiation pressure in bins B2 and B3 pushes out the BH$^\star$ envelope, decreasing its optical depth, allowing increasing escape of AGN radiation to form a narrow-line region (NLR), the accretion disk continuum appearing in B3; (iii) in bins B4 and B5, the BH$^\star$ loses more of its envelope, further decreasing the Balmer break and increasing the exposure of the partially obscured accretion disk, which powers enhanced NLR emission. The gas shed by the envelope may later pile up to form a dusty torus. A young, metal-poor SB component is required in B1--B2 and is consistent with the UV continuum along the whole sequence. 

\end{abstract}

\keywords{Active Galactic Nuclei (AGN) --- Little Red Dots --- Star formation --- Early Universe --- Black Hole Star --- Supermassive Black Holes}


\section{Introduction} \label{sec:intro}

A puzzling discovery about the early Universe ($z \gtrsim 3$) with the James Webb Space Telescope (JWST) is the Little Red Dots (LRDs) \citep[e.g.,][]{Harikane23,Maiolino23,Matthee24}: compact ($\sim$\,100\,pc) galaxies with spectra showing broad Hydrogen emission lines, supporting their identification as Active Galactic Nuclei (AGN) \citep[e.g.,][]{Larson+23,Kocevski+23}. The main peculiarities of the LRDs are their rest-frame UV blue slopes and optical red slopes, leading to a ``V-shaped" spectrum, with the ``V" observed at the Balmer break. Initial hypotheses for the origin of the UV continuum were scattered AGN light or unobscured star formation \citep[e.g.][]{Greene24}, while the optical red continuum was initially proposed to be due to an obscured AGN powered by 10$^6$--10$^8$ M$_\odot$ black holes radiating at 10--40\% of the Eddington limit \citep[e.g.][]{Akins24}. 

Since then, alternative interpretative frameworks have been proposed by several authors. \citet{Setton24} suggested that the observed change in spectral slope—from blue in the ultraviolet to red in the optical—occurring at the Balmer limit ($\lambda = 3646$\,\AA) is indicative of a single emitting component associated with Hydrogen at a characteristic temperature of $T \sim 10^4$\,K. A non-stellar origin for the spectral features of LRDs has also been proposed by \citet{Inayoshi24}. More recently, \citet{Pacucci+26} argued that the spectra of LRDs can be explained by emission from an accreting Direct Collapse Black Hole (DCBH). In their scenario, the ultraviolet continuum is produced by reprocessed radiation from the DCBH, implying that these systems may represent sites of heavy black hole seed formation in the early Universe. An analysis of the spectral energy distribution (SED) of 341 LRDs by \citet{Kocevski+25} has led to the conclusion that the LRDs represent a phase of obscured black hole growth in the early Universe. 

Further recent developments include the works of \citet{Naidu+25,Ji+25,deGraaff+25,Ivey+26} that discovered extremely red LRDs with similar very high Balmer breaks and Hydrogen (H) line emission, with high resolution spectra showing absorption in the H lines. These sources are known, respectively, as ``MoM-BH*-1", ``Blackthunder" and ``The Cliff", that have been interpreted as due to an early black hole embedded in dense gas growing via super-Eddington accretion, a ``Black Hole Star" \citep{Naidu+25}, hereafter BH$^\star$. In these objects, radiation from the BH$^\star$ appears to dominate almost all observed light, leaving a limited relative contribution from the host galaxy. Subsequent papers have argued that LRDs intrinsically may all host these sources, with the only variation in SED type being the host galaxy contribution \citep{Barro+26,Sun+26,Perez-Gonzalez+26}.


In the present paper we investigate the hypothesis that the different SED types of LRDs are not due to different host galaxy contributions but are due to evolution from a BH$^\star$ dominated phase to an AGN-dominated phase. 


To do this, we revisit the 124 LRD PRISM JWST spectra and corresponding measurements from \citet{deGraaff+25b}.
 After grouping spectra of similar rest-frame continuum properties, we revisit correlations among the emission-line properties and the continuum that suggest evolution from the reddest to the bluest spectra and perform spectral synthesis of the UV-optical continuum to investigate if the continuum components also support evolution. 

This paper is organized as follows: in Sect.~\ref{sec:2} we present the LRD sample, their spectra and relevant measurements of the continuum and emission lines; in Sect.~\ref{Sec:continuum} we discuss the continuum properties, grouping the spectra according to the strength of the flux ratio F5500\AA/F3646\AA (Balmer break) and discuss absorptions observed in the broad emission lines; in Sect.~\ref{sec:emission lines} we discuss the emission lines and relation to the continuum properties; in Sect.~\ref{sec:summary of properties} we present a summary of the LRD properties; in Sect.~\ref{sec: modelling of LRD continuum} we perform spectral synthesis of the mean spectra from each group; in Sect.~\ref{sec:discussion} we discuss the results of the synthesis; in Sect.~\ref{sec:scenario} we propose an evolutionary scenario. Our main conclusions are summarized in Sect.~\ref{sec:conclusion}, while some complementary information is shown in the Appendix. 


\section{Sample, Data and Measurements}

\label{sec:2}

\begin{figure}
    \centering
    \hspace{-1cm}
    \includegraphics[scale=.58]{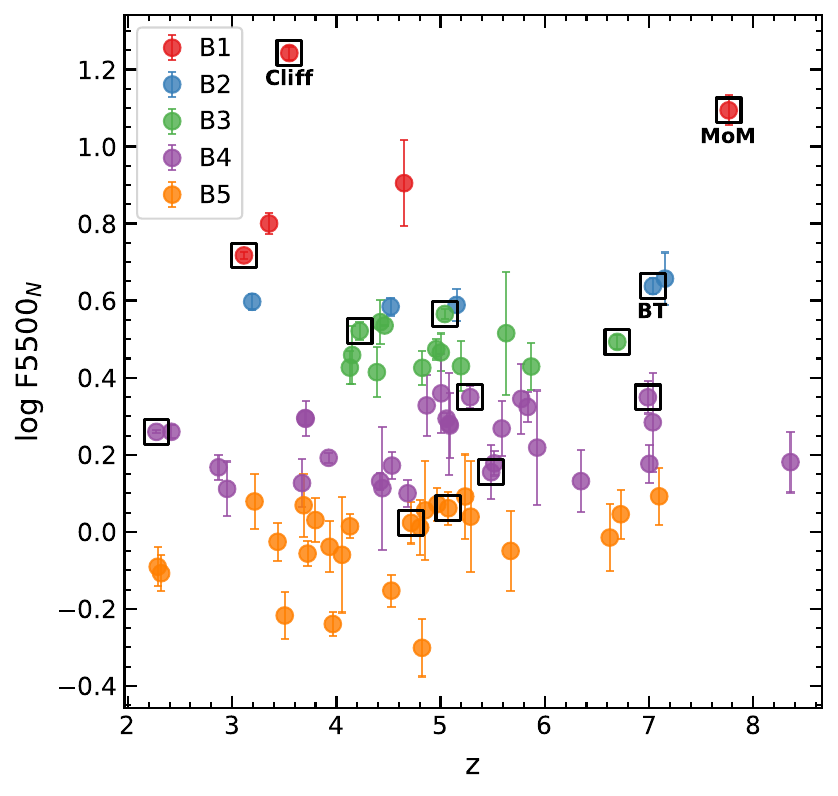}
    \caption{Normalized flux F5500$_{\mathrm{N}}$ vs. redshift for the 78 LRDs analysed in this work \citep[from][]{deGraaff+25b}. Different colors refer to bins B1--B5 (Sect.~\ref{Sec:continuum}). Error bars show mean flux uncertainties. Black squares indicate presence of absorptions in broad-line profiles.}
\label{fig:redshifts}
\end{figure}

We have downloaded 124 LRD PRISM spectra of \citet{deGraaff+25b} from the DAWN JWST Archive (DJA), together with their Table A2, containing emission-line measurements obtained from these and from  higher resolution NIRSpec spectra available for approximately half of the sample. 

To characterize the LRD continua, we first inspected the spectra and applied a series of quality-selection criteria: (i) 16 duplicate observations were removed, retaining only the spectrum with the highest signal-to-noise ratio (S/N) for each object; (ii) 23 sources with S/N $<2.5$ at optical wavelengths (centered at $\approx$\,5500\AA) were discarded to ensure a robust detection of the strength of the optical continuum; (iii) we further excluded spectra of 7 additional sources due to difficulties in the normalization of the spectra, as the normalization region presented mostly negative values, leading to highly uncertain values of the parameter F5500$_{\mathrm{N}}$, used in our analysis (see discussion below),  and/or because their spectral coverage did not extend to $\lambda = 5500$\,\AA. The final sample consists of 78 sources, whose identifications and properties are listed in Table \texttt{storchibergmann\_lrds\_2026.csv}, released together with this work, with Table\,\ref{tab:data} in the Appendix showing the information listed in each column of this table.

We corrected the PRISM spectra of these 78 LRDs for redshift and normalized them over the wavelength interval $\lambda\lambda\,3446$–$3646$\AA\ by computing the median flux in this range and dividing each spectrum by this value. The normalization region was chosen approximately at the Balmer jump, given the fundamental importance of this spectral feature in characterizing LRD spectra.

We subsequently computed, from the normalized spectra, mean flux densities centered at $\lambda = 5500$\AA\ (within a 200\,\AA\ spectral window), hereafter denoted F5500$_{\mathrm{N}}$, that can be considered our measurement of the Balmer break (similarly to that adopted by \citealt{Matthee+26}). Its value is also given in Table\,\ref{tab:data}. And, in order to investigate a possible relation between the UV and optical continua, we have used the slope $\beta_{UV}$ given in Table 2 of \citet{deGraaff+25b} to characterize the UV continuum.

Finally, we have also identified, among the LRDs, sources presenting absorption components in the broad lines (H$\alpha$, H$\beta$ and/or He lines), drawn mostly from the study of \citet[][and references therein]{Juodzbalis+26}. The absorption components are mostly blueshifted relative to the profile center, with only three sources -- the Cliff, MOM and BT -- showing absorptions at the systemic velocity or slightly redshifted (see Sec. \ref{sec:absorptions}).

Figure \ref{fig:redshifts} shows the redshift distribution of the final sample of LRDs analysed here: $2 \le z \le 8.5$. The different colors identify the different ranges of F5500$_{\mathrm{N}}$ values in their spectra, as discussed in the following Section\,\ref{Sec:continuum}. Black squares surrounding the symbols identify the sources with absorption components in the corresponding broad emission lines.


\begin{figure}
            \centering
            \hspace{-1cm}
            \includegraphics[scale=.58]{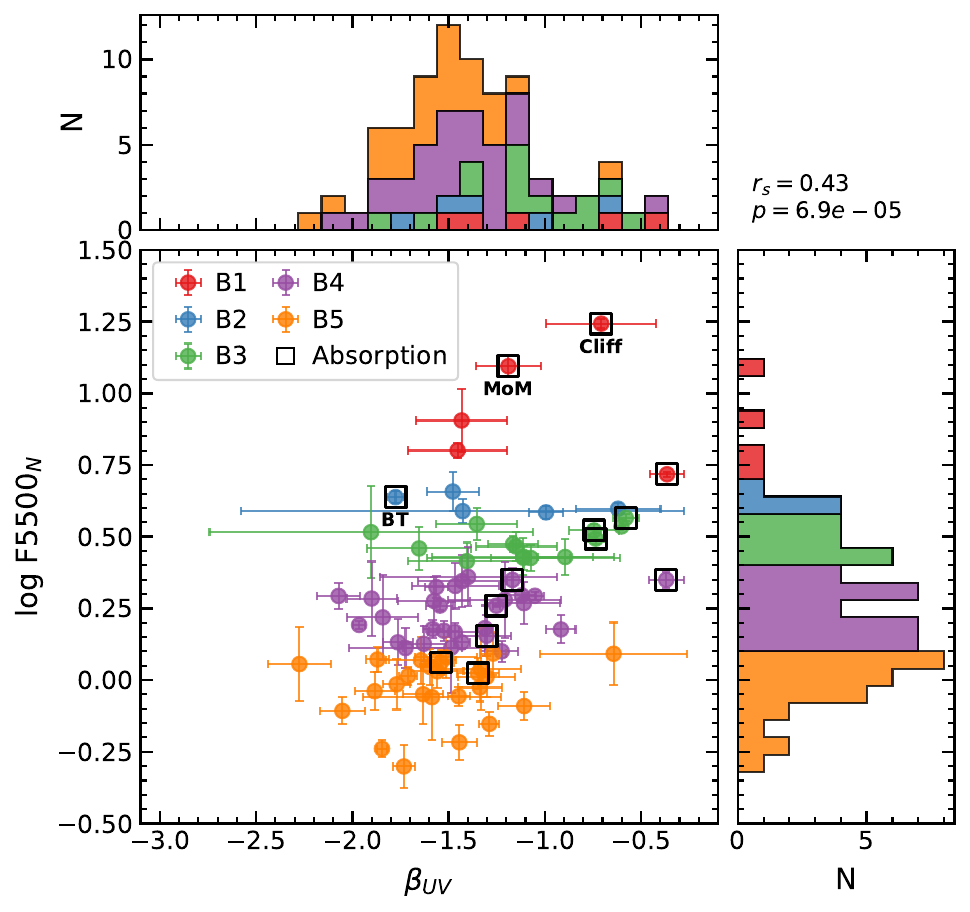}
    \caption{Normalized flux values F5500$_{\mathrm{N}}$ vs. $\beta_{UV}$ and corresponding histograms. The colors refer to the spectra from bins B1--B5 discussed in Sec.\,\ref{Sec:continuum}. Error bars show mean flux uncertainties. The black squares around the symbols indicate the presence of absorptions in broad H lines of the spectra.}
            \label{fig:histograms}
\end{figure}      

\section{Continuum Analysis}
\label{Sec:continuum}
 
Figure\,\ref{fig:histograms} presents the relation between F5500$_{\mathrm{N}}$ and $\beta_{UV}$, together with the corresponding distributions of their values. F5500$_{\mathrm{N}}$ spans the range $\approx$\,0.5--17.5, 
with typical uncertainties of $\sim\,0.3$. A couple of LRDs stand out: ``The Cliff" \citep{deGraaff+25} (hereafter Cliff), with F5500$_{\mathrm{N}} \approx 17.5$, and ``MoM-BH*-1" (hereafter MOM) with F5500$_N \approx 12.5$ \citep{Naidu+25}. Both the Cliff and MOM show absorptions in their broad emission-line profiles, with the Cliff showing a rare redshifted absorption while in MOM the absorption occurs at the center of the profile and is very broad. 

Approximately 70\% of the sources have F5500$_N \le 2.5$, while the remaining $\approx$\,30\% of the LRDs display larger F5500$_N$ values. The distribution of values $-2.5 \le \beta_{\mathrm{UV}} \le -0.4$ is narrower than that of F5500$_N$, considering the errors (that are frequently higher than 0.5), corresponding to a mean UV slope of $\left\langle \beta_{\mathrm{UV}} \right\rangle= -1.37\pm 0.4$.

A weak correlation is observed between F5500$_{\mathrm{N}}$ and $\beta_{\mathrm{UV}}$ in Fig.\,\ref{fig:histograms}, as indicated by the Spearman rank correlation coefficient ($r_s$= 0.43) and its corresponding $p$-value ($6.9\,\times\,10^{-5}$). This indicates that redder sources in the optical, with higher F5500$_{\mathrm{N}}$ values, tend to have also higher $\beta_{\mathrm{UV}}$, thus being redder (or less blue) also in the UV. A correlation between the Balmer break and $\beta_{\mathrm{UV}}$ was already pointed out by \citet{deGraaff+25b}, and is similar to this one we found, as F5500$_{\mathrm{N}}$ can be considered a measure of the Balmer break, as pointed out above. 

The high F5500$_{\mathrm{N}}$ values of the Cliff and MOM, along with a few other sources in Fig.\,\ref{fig:histograms}, support their identification as sources dominated by a BH$^\star$ \citep{deGraaff+25,Naidu+25}, characterized by high Eddington ratio accretion to a nuclear black hole with typical mass of $\approx 10^{6-7}$\,M$_\odot$, in which radiation from the accretion disk is absorbed and reprocessed by an optically thick envelope, leading to a ``blackbody-like" emission at temperatures in the range 3000--6000\,K peaking mostly in the optical. Other LRDs show systematically lower values, suggesting that, although there still is a BH$^\star$ component, its relative contribution to the observed spectra is lower. In order to quantify such trends across the LRD population spectra, we have arbitrarily binned them in intervals of F5500$_{\mathrm{N}}$ values that were selected to comprise at least 5 sources, but with similar optical continuum shapes and strengths. We have thus defined 5 bins: {\bf B1:} $F5500_N \ge 5$ (5 sources); {\bf B2:} $3.75 < F5500_N < 5$ (5 sources); {\bf B3:} $2.5 < F5500_N \leq 3.75$ (14 sources); {\bf B4:} $1.25 < F5500_N \leq 2.5$ (29 sources); and {\bf B5:} $0 < F5500 _N \leq 1.25$ (25 sources).


\subsection{Spectral bins}

\begin{figure}
            \centering
            \includegraphics[scale=.49]{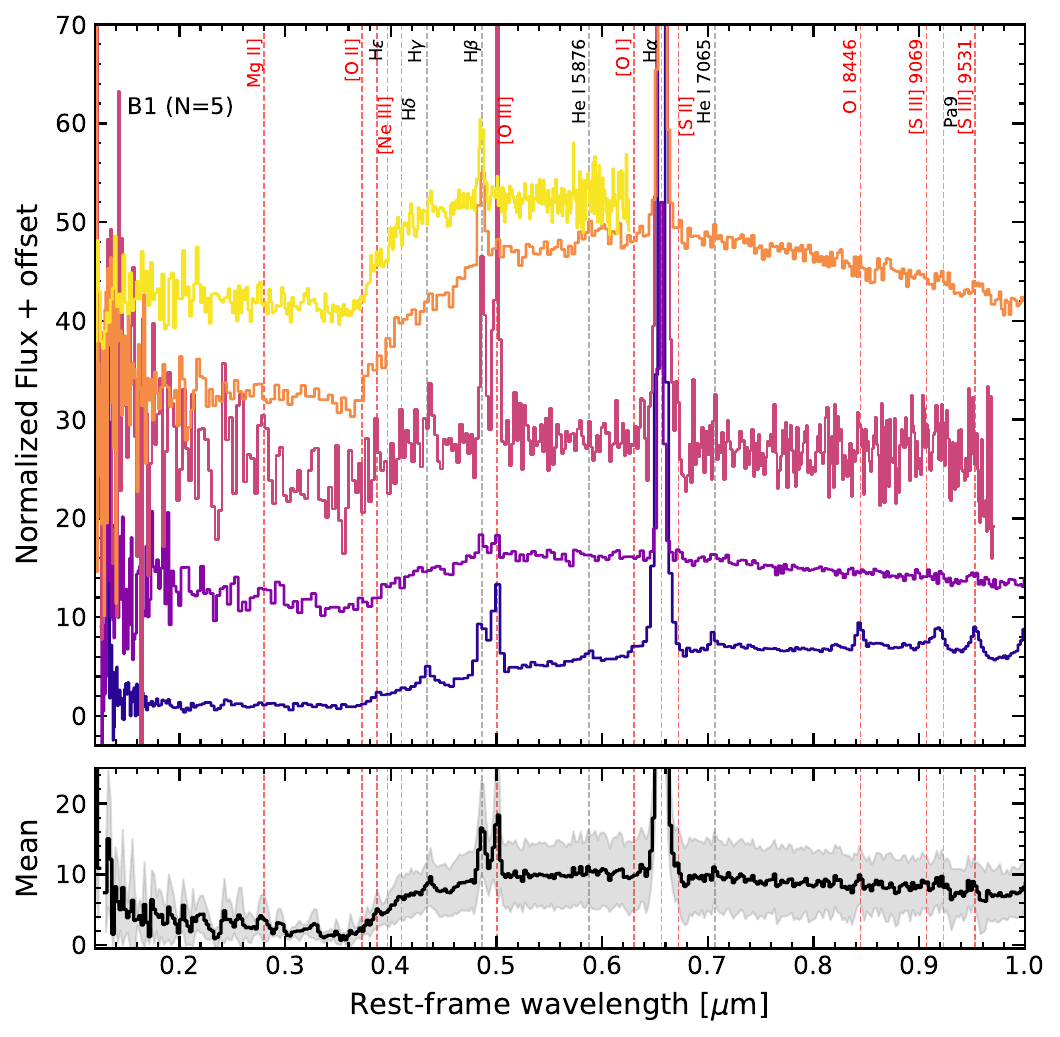}   
            \caption{Top: Rest-frame spectral distributions of LRDs from bin B1 (F5500$_{\mathrm{N}} \ge 5$). The spectra are arbitrarily shifted vertically for better visualization, with redshifts increasing from bottom to top. Bottom: mean from all spectra for $\lambda\le 6700$\AA\ and subsets of the spectra for longer wavelengths. Shaded regions represent the standard deviation of the mean. Main emission lines are identified via dashed vertical lines; in black, H and He lines; in red, other emission lines.}
            \label{fig:meansB1}

\end{figure}



\begin{figure}
            \centering
            \includegraphics[width=0.49\textwidth]{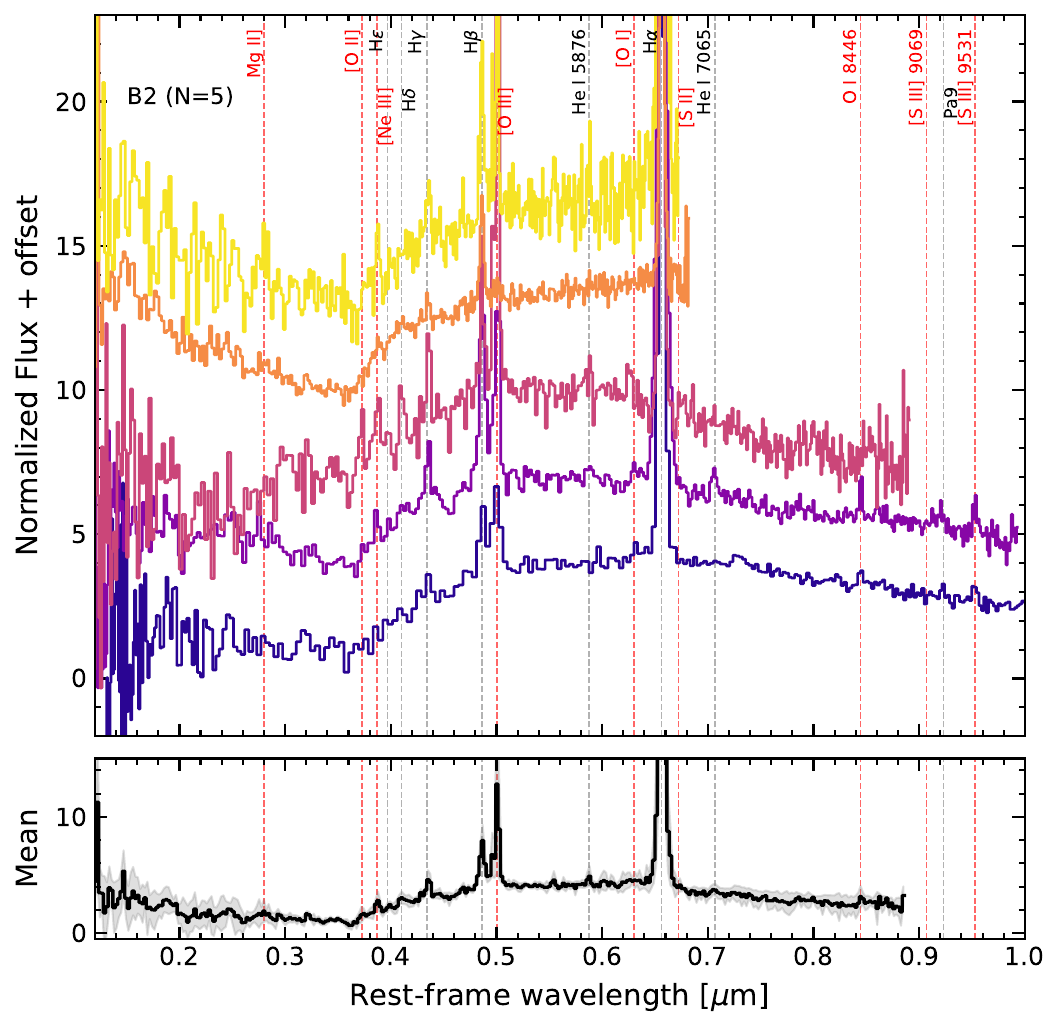}    
            \caption{Similar to Fig.\,\ref{fig:meansB1} for LRDs of bin B2, corresponding to $3.75 < F5500_N < 5$.}
            \label{fig:meansB2}

\end{figure}

\begin{figure}
            \centering
            \includegraphics[width=0.49\textwidth]{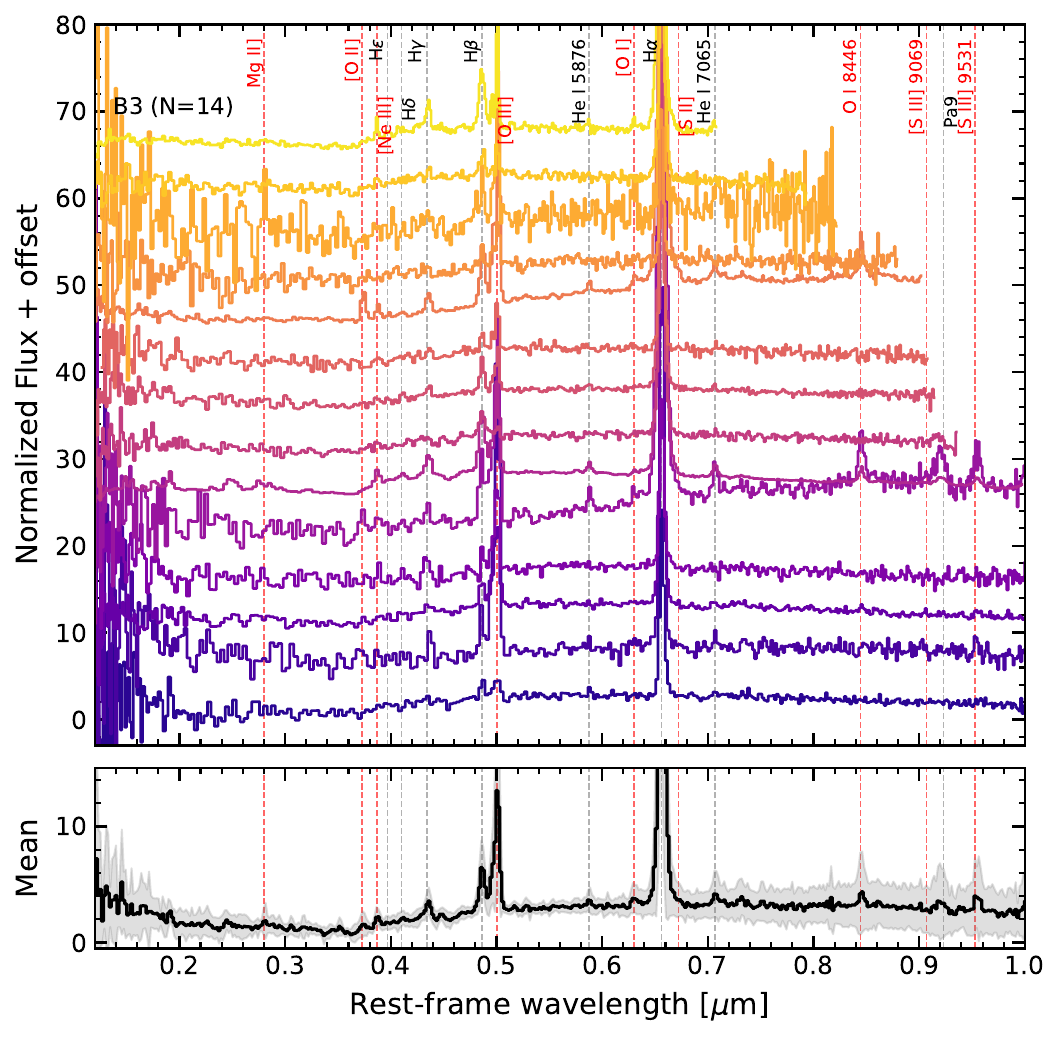}    
            \caption{Similar to Fig.\,\ref{fig:meansB1} for LRDs of bin B3, corresponding to $2.5 < $ F5500$_{\mathrm{N}}\le 3.75$.}
            \label{fig:meansB3}

\end{figure}

\begin{figure}
            \centering
            \includegraphics[width=0.49\textwidth]{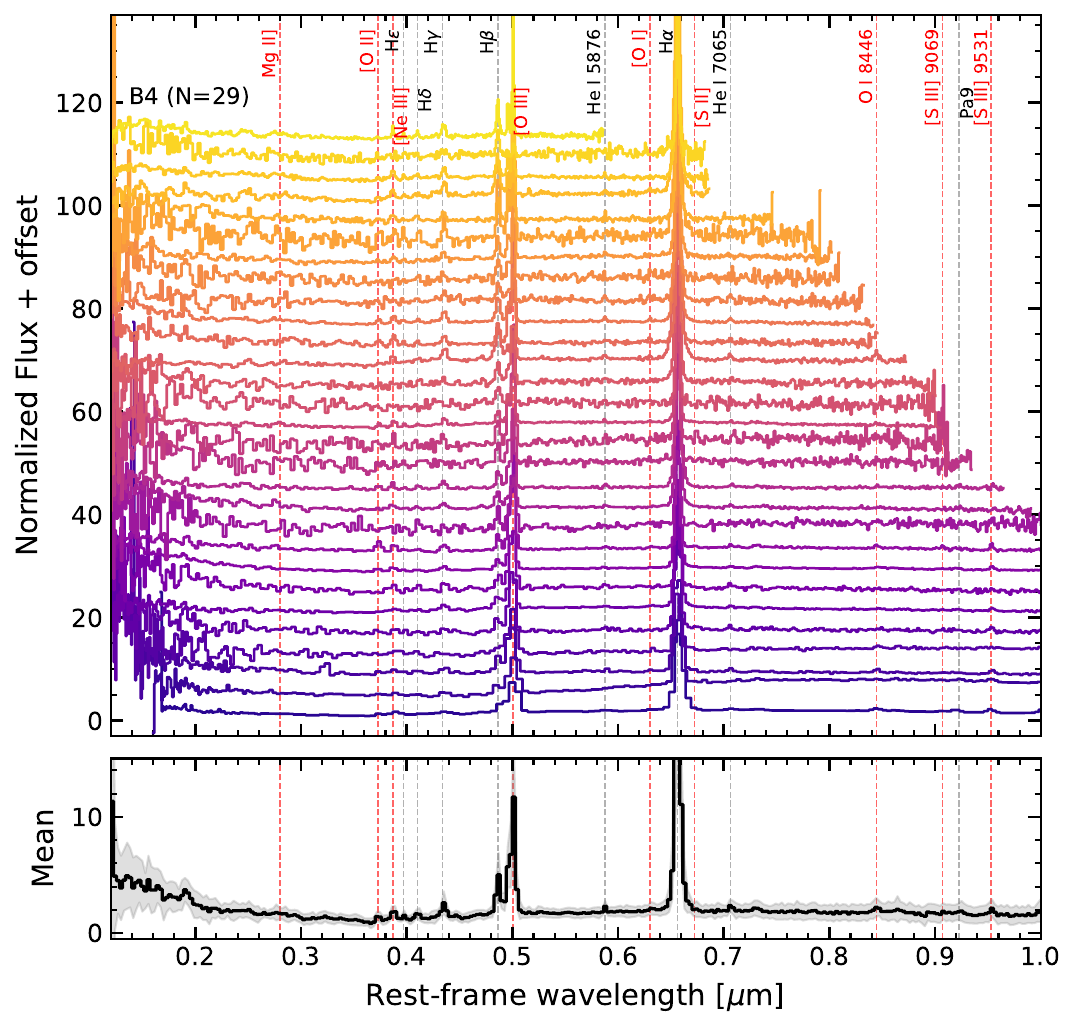}    
            \caption{Similar to Fig.\,\ref{fig:meansB1} for LRDs of bin B4, corresponding to $1.25 < F5500_N \leq 2.5$.}
            \label{fig:meansB4}

\end{figure}

\begin{figure}
            \centering
            \includegraphics[width=0.49\textwidth]{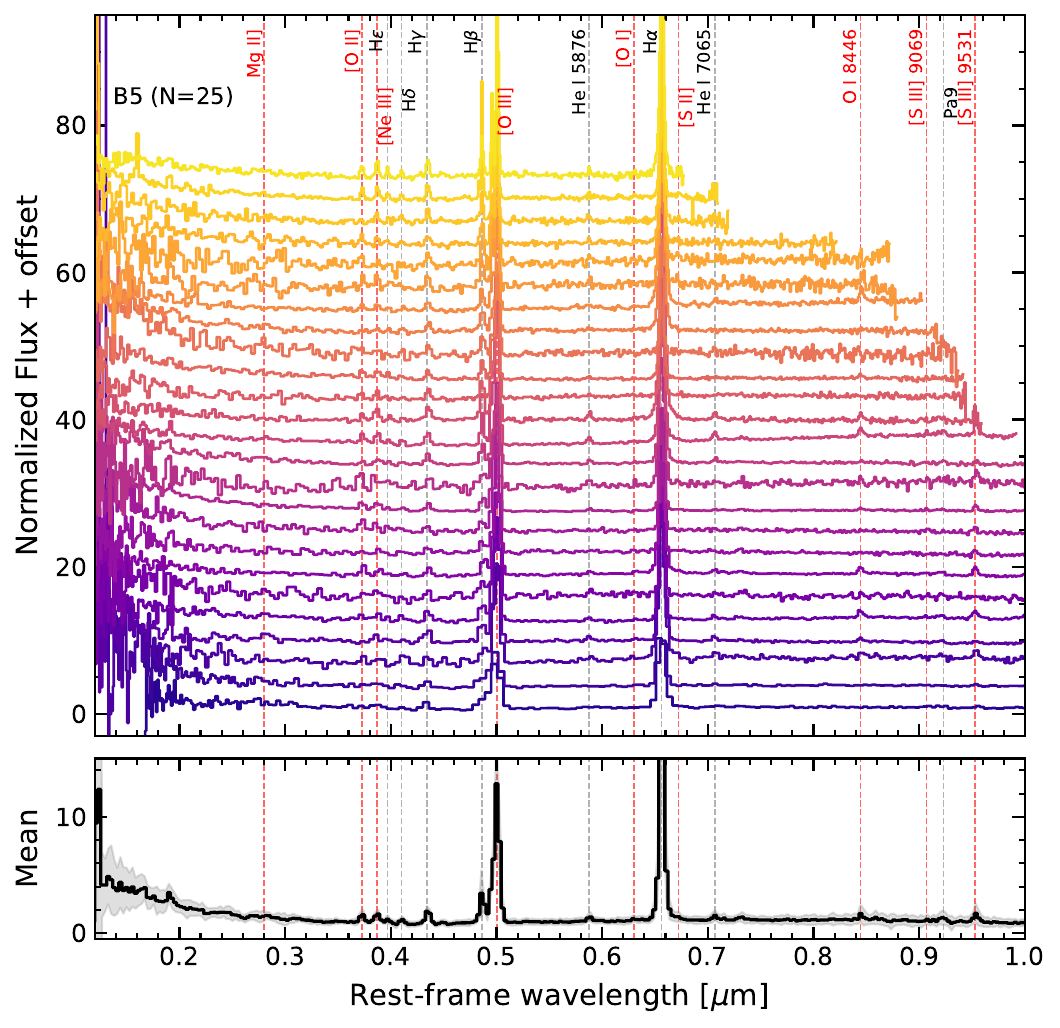}    
            \caption{Similar to Fig.\,\ref{fig:meansB1} for LRDs for bin B5, corresponding to  $0 < F5500_N \leq 1.25$.}
            \label{fig:meansB5}

\end{figure}

The spectra of the different bins are shown in Figs.\,\ref{fig:meansB1}--\ref{fig:meansB5}. Individual spectra are shown in the top panels, corresponding to increasing redshifts from bottom to top. At the bottom panels, we show the mean of all the spectra of the bin, with the gray-shaded region corresponding to the standard deviation ($\sigma$) of the mean.

Fig.\,\ref{fig:meansB1} shows the spectra from bin B1, comprising 5 sources with $F5500_N \ge 5$. The mean spectrum has a very large $\sigma_{F5500_N} \approx 5$, resulting from the strong variation of the spectra in this bin, with $5<F5500_N\le17.5$. In the UV, the mean $\beta_{UV}$ is $-1.03$.

Fig.\,\ref{fig:meansB2} shows the spectra of bin B2. The 2 highest redshift ones (at the top in the figure) extend in wavelength only to 0.67$\mu$m in the rest frame. The curvature of the optical spectra of these two sources suggests their flux may increase to longer wavelengths, not covered by the observations. The mean spectrum, beyond 0.67$\mu$m, was obtained only with the three lowest redshift spectra. Uncertainties thus increase in the optical from $\sigma=0.5$ in normalized units for $\lambda < 0.67 \mu$m to $\approx$\,1 for longer wavelengths. The mean $\beta_{UV}$ is $-1.26$.

Fig.\,\ref{fig:meansB3} shows the spectra from bin B3, comprising 14 sources. They present very similar curvatures in the optical, with $\sigma\approx$ 0.5--1. The mean $\beta_{UV}$ is $-1.11$.

Figs.\,\ref{fig:meansB4} and \ref{fig:meansB5} show spectra from bins B4, comprising 29 sources, and B5, comprising 25 sources. The spectra in these bins are very similar to each other, with a small $\sigma$ in the mean spectra of $\approx$ 0.5 in the optical. The mean $\beta_{UV}$ values are $-1.43$ for B4 and $-1.55$ for B5.


The mean normalized spectra of all the bins are shown together in Fig.\,\ref{fig:means} in the Appendix.



\begin{figure}
            \centering
            \includegraphics[width=0.45\textwidth]{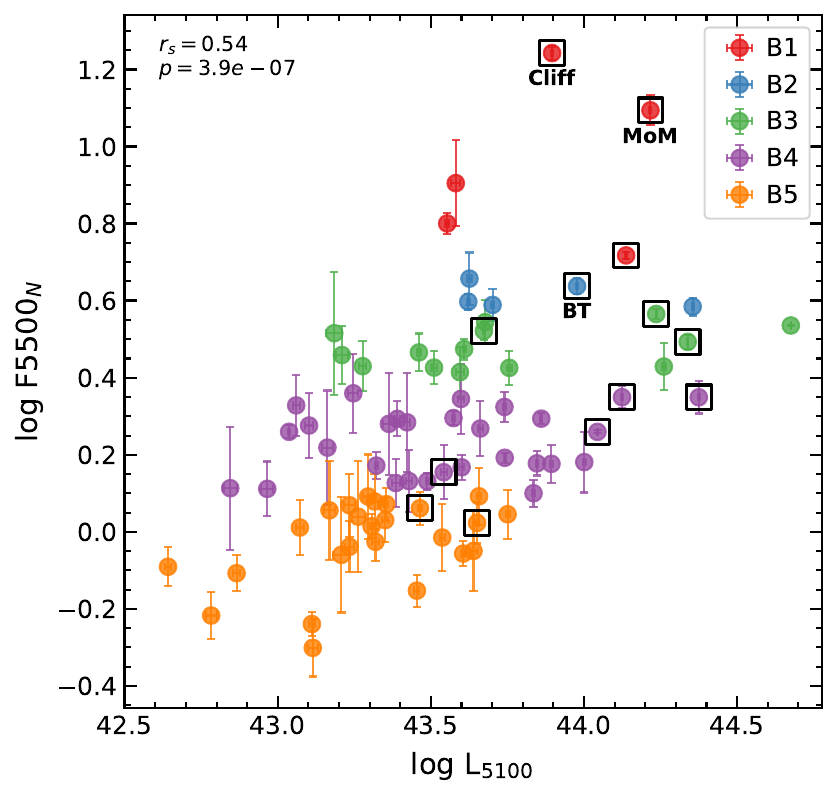}  
            \caption{Relation between log\,F5500$_{\mathrm{N}}$ and log\,L5100. Squares around the symbols identify the LRDs with absorption in the profiles of the broad lines.}
            \label{fig:F5500NxL5100}
\end{figure}

To complete our overview of the LRD continuum properties, in Fig. \ref{fig:F5500NxL5100} we present the relation between F5500$_{\mathrm{N}}$ and the continuum luminosity L5100, also extracted from Table A2 of \citet{deGraaff+25b}. F5500$_{\mathrm{N}}$ correlates with L5100, as indicated by the Spearman rank coefficient ($r_s$= 0.54) and p-value ($p = 3.9\times10^{-7}$): sources with high F5500$_{\mathrm{N}}$ tend to have high continuum luminosities L5100, supporting the equivalent correlation between the Balmer break and the continuum luminosity already pointed out by \citet{deGraaff+25b}.

\begin{figure*}[!hbtp]
            \includegraphics[scale=0.7]{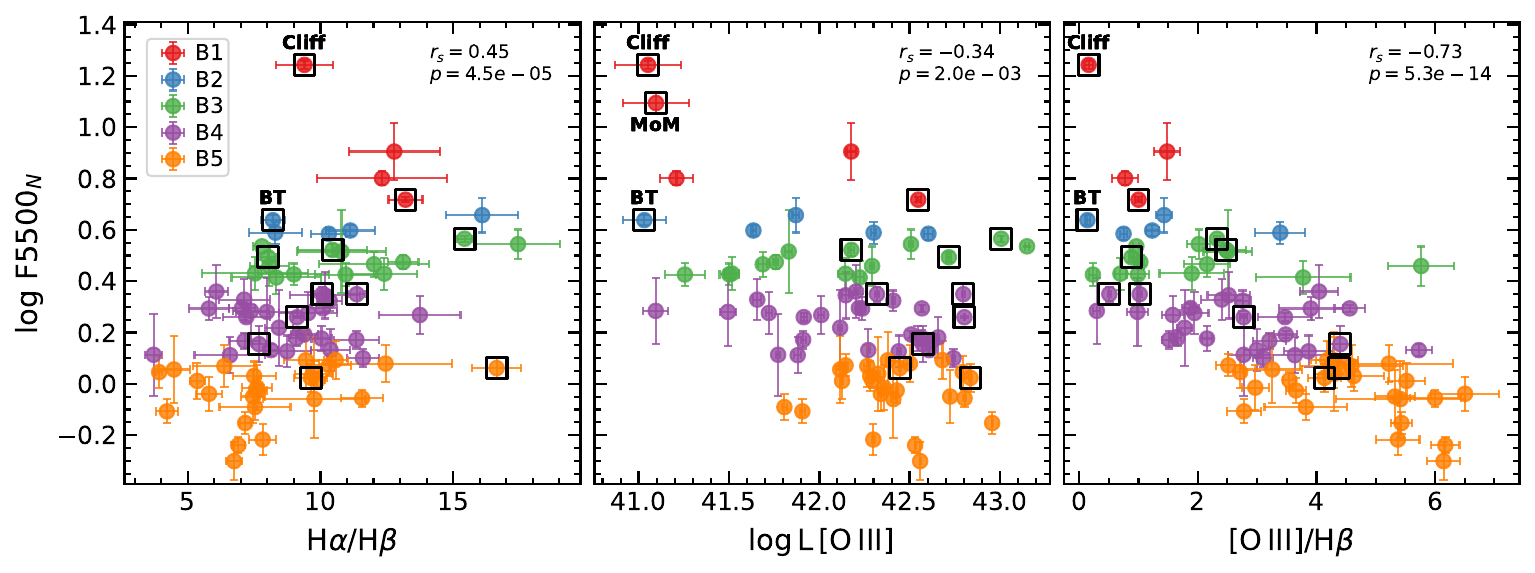}   
            \caption{Relation between F5500$_{\mathrm{N}}$ and emission line properties.}
            \label{fig:emission}
\end{figure*}


\subsection{Dense gas revealed by absorptions in the broad lines and strong Balmer break}
\label{sec:absorptions}


The presence of high-density gas in LRDs has been argued by \citet{Naidu+25}, via the discovery of an absorption line in the center of the broad H$\beta$ line profile of MOM. Other cases are the Cliff \citep{deGraaff+25,Ivey+26}, and ``BlackTHUNDER" (hereafter BT), a lensed LRD at $z$= 7.04 \citep{Ji+25} that shows a somewhat redshifted ($\approx 100$\,km\,s$^{-1}$) absorption in the broad H$\beta$ line. These sources also have large Balmer breaks in the spectra, and both the large breaks and absorption features are signatures of extremely dense, turbulent gas surrounding the BLR \citep[see also][]{Inayoshi24}. More recently, using NIRSpec/IFS data \citet{DEugenio+26} further confirmed a connection between the absorption in the broad H$\alpha$ profile and the strong Balmer break in the `BlackTHUNDER' LRD.

The presence of dense gas surrounding the BLR was also claimed by \citet{Rusakov+26} who studied the profiles of broad emission lines in 11 LRDs. They argued that these profiles can be reproduced by models in which the broadening partially results from electron scattering in dense gas rather than gravitational motions around a supermassive black hole, requiring less massive black holes to reproduce the line widths in LRDs.


\citet{Juodzbalis+26} further inspected absorption features in the broad lines (H$\alpha$, H$\beta$ and He lines) of LRDs and detected them in 13 sources out of a sample of 35 LRDs. These sources overlap some from the previous studies above, and have been flagged in our figures through squares around the symbols of the corresponding LRDs, as mentioned in Sec.\,\ref{sec:2}. The LRDs showing these absorptions in our sample are identified, together with the corresponding references, in Table \ref{tab:absorption_references} in the Appendix and comprise 17\% of our sample.

\citet{Juodzbalis+26} calculated the velocities of the absorption lines and found them ``either at systemic redshift" ($\delta v <$ 100 km\,s$^ {-1}$) -- seen in the Cliff, MOM and BT, or significantly blueshifted ($\delta  v <-200$\,km\,s$^{-1}$), seen in the rest of our sources with these absorptions. 
\citet{Juodzbalis+26} also found a significant correlation between the velocity of the blueshifted Balmer absorption and the \oiii\,$\lambda$\,5007 narrow line luminosity, suggesting a common driving mechanism, consistent with radiatively-driven outflows, where
the BH$^\star$ envelope and BLR are pushed away by radiation pressure from the accretion disk, inflating and disrupting the envelope, allowing the escape of this radiation. We point out that among the LRDs with the lowest L\oiii\ and \oiii/H$\beta$ ratios are the Cliff, MOM and BT, which show \rredt{absorptions at the systemic velocity or slightly redshifted}, supporting that they are in a phase in which the BH$^\star$ envelope is still contracting or at least not yet expanding. The other LRDs, that show increasing contribution of high ionization lines to the spectra show the absorption lines in blueshift, supporting the subsequent expansion of the BH$^\star$ envelope. 

Figure \ref{fig:F5500NxL5100} shows that the sources with (mostly blueshifted) absorptions tend to have high L5100 luminosities, consistent with the outflows being observed when the source is more luminous.

Figure \ref{fig:F5500NxL5100} also shows that most sources with absorptions in the broad lines tend to have high F5500$_{\mathrm{N}}$ -- a measure of the Balmer break -- supporting a connection between the absorptions and the Balmer break, consistent with both being the signature of the same property: an increased optical depth due to the presence of dense gas.

\begin{figure*}[!hbtp]
            \includegraphics[scale=0.6]{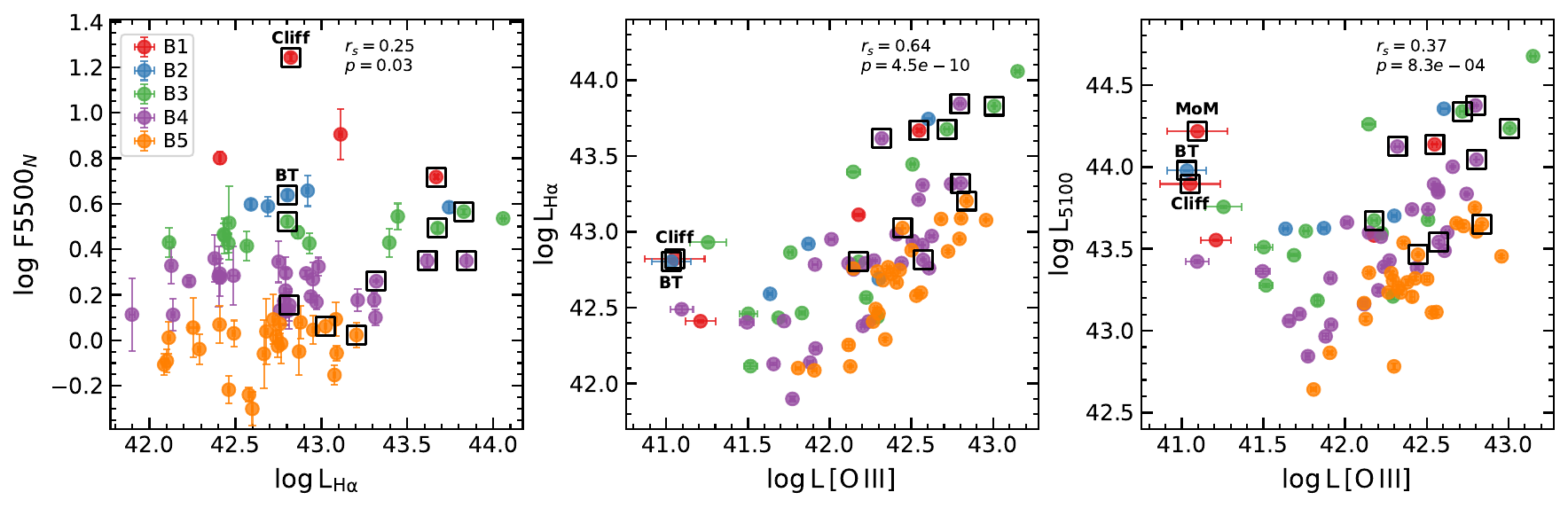}   
            \caption{Relations between emission line properties and continuum properties.}
            \label{fig:emission2}
\end{figure*}

\section{Relation with emission lines}
\label{sec:emission lines}

Figs.\,\ref{fig:meansB1}--\ref{fig:meansB5} show the rich emission-line content of the spectra, ranging from H and He recombination lines to transitions of heavier elements (O, S, Ne, Mg), including high-excitation lines such as \oiii$\lambda$5007\AA, \siii$\lambda$9531\AA, and \neiii$\lambda$3869\AA. 

Using the emission-line luminosities and line ratios from \citet{deGraaff+25b}, we plot, in Fig.\,\ref{fig:emission}, log F5500$_{\mathrm{N}}$ vs.  H$\alpha$/H$\beta$, log L\oiii\  and \oiii/H$\beta$. In Fig.\,\ref{fig:emission2}, we plot log F5500$_{\mathrm{N}}$ vs. log H$\alpha$, log H$\alpha$ vs. log L\oiii\ and log L5100 vs. log L\oiii. We list all the corresponding values, together with our continuum measurements, in Table \ref{tab:data} (Appendix). 

We find some correlation between F5500$_N$ and the H$\alpha$/H$\beta$ ratio, according to $r_s=0.45$ and p=4.5$\times 10^{-5}$: the sources with higher F5500$_N$ values tend to have higher H$\alpha$/H$\beta$ ratios. This result was already pointed out by \citet{deGraaff+25b}: the Balmer decrements of LRDs are typically very high, and the sources with highest Balmer breaks also have the strongest continuum luminosities, as pointed out in the previous Section.

If these high H$\alpha$/H$\beta$ ratios are due to obscuration by dust, it indicates a reddening in the range $1\lesssim A_V \lesssim 6$, and would imply that, the redder the optical continuum is, the dustier is the line-emitting gas. Alternatively, the high H$\alpha$/H$\beta$ ratio may be driven by scattering and collisional excitation of mostly H$\alpha$ in dense gas \citep[e.g.][]{deGraaff+25b,Rusakov+26}. The LRDs with absorptions tend to have high H$\alpha$/H$\beta > 7.5$.

The central and rightmost panels of Fig.\,\ref{fig:emission} show that F5500$_{\mathrm{N}}$ is (weakly) inversely correlated with L\oiii\ with a stronger correlation with the line ratio \oiii/H$\beta$, with $r_s=-0.73$ and p=5.3$\times 10^{-14}$: the sources with lowest F5500$_N$ tend to have the highest ratios, that are typical of AGN (taking into account the fact that the H$\beta$ here includes both the narrow and broad components).


Our findings are in agreement with those from \citet{deGraaff+25b}, \citet{Sun+26}, \citet{Matthee+26}, and \citet{Perez-Gonzalez+26} who have reported an inverse correlation between the equivalent width/strength of \oiii\ and the Balmer break strength (equivalent to F5500$_N$). We find an even stronger (inverse) correlation of F5500$_N$ with \oiii/H$\beta$, a result also reported in some of the above studies.  

The left panel of Fig.\,\ref{fig:emission2} shows a weak correlation between F5500$_{\mathrm{N}}$ and H$\alpha$, contrary to the anti-correlation found between F5500$_{\mathrm{N}}$ and L\oiii, supporting also a distinct origin for \oiii\ and H$\alpha$. On the other hand, the central panel of Fig.\,\ref{fig:emission2} shows a correlation between H$\alpha$ and L\oiii. Inspection of this panel shows that the distribution of the sources in each bin defines diagonals in which the B5 sequence shows the highest L\oiii\ and the B1 the lowest. For each L\oiii, B5 tends to show the lowest LH$\alpha$ values and B1 tends to show the highest. 

The rightmost panel of Fig.\,\ref{fig:emission2} shows a weak correlation between L5100 and L\oiii, with the behaviour of the sources in this plot being similar to that in the LH$\alpha$ vs. L\oiii\ plot: there is a better correlation for the B5 (orange symbols) sources, and the correlation becomes weaker towards B3, B2 and weakest at B1. This implies a similar origin for L5100 and L\oiii\ for B5 and (partially) for B4 sources and increasingly distinct for B3, B2 and B1 sources.


\section{Summary of the LRD properties}
\label{sec:summary of properties}

The properties of the LRD sample
can be summarized as follows:

\begin{enumerate}

    \item The normalized flux F5500$_{\mathrm{N}}$ shows a range of values $0.5 <$ F5500$_{\mathrm{N}} \le 17.5$; this parameter can be considered a measure of the Balmer break in the spectra; 

    \item Only 5/78 (6\%) LRDs have F5500$_{\mathrm{N}}>5$, while 19/78 (24\%) have 2.5$<$F5500$_{\mathrm{N}}\le 5$, and 70\% of the LRDs have F5500$_{\mathrm{N}}<2.5$, in bins B4 and B5;


    \item There is a correlation between F5500$_{\mathrm{N}}$ and the continuum luminosity L5100: the sources with strongest F5500$_{\mathrm{N}}$ have the highest L5100;

    \item At least 13/78 (17\%) of the sources have absorptions -- which, together with the large Balmer break, indicate the presence of dense gas; 
    
    \item The absorptions tend to be observed in the LRDs with the highest F5500$_{\mathrm{N}}$ and L5100 values, corresponding to those with largest contributions from the BH$^\star$ and largest Balmer breaks; 
    
    \item In the three LRDs with the highest F5500$_N$ -- Cliff, MOM and BT -- the absorptions are at the systemic velocity or slightly redshifted, while in the others with lower F5500$_{\mathrm{N}}$, they are blueshifted, with the corresponding negative velocity \rredt{correlating with the \oiii\ luminosity \citep{Juodzbalis+26}; these sources also tend to have high L5100};

    \item The negative velocities can be interpreted as originating in expanding gas pushing the gas surrounding the BH$^\star$ due to radiation pressure (as previously pointed out by \citet{Juodzbalis+26});

    \item There is a correlation between F5500$_{\mathrm{N}}$ and H$\alpha$/H$\beta$, that can be interpreted as due to reddening and/or to 
    collisional excitation and electron scattering in the BH$^\star$ envelope (previously pointed out by \citet{deGraaff+25b} and \citet{Matthee+26});

    \item There is an inverse correlation between F5500$_N$ and L\oiii: the sources with highest F5500$_{\mathrm{N}}$ are those that show the lowest L\oiii. A stronger inverse correlation is observed between F5500$_{\mathrm{N}}$ and the line ratio \oiii/H$\beta$, representative of the gas excitation: 
    Previous similar inverse correlations have been found between F5500/F3600 and \oiii\ equivalent width by \citet{deGraaff+25b} and \citet{Matthee+26}.


    
\end{enumerate}

Our interpretation of these changes from bins B1 to B5 is 
the evolution of a SMBH growing fast (near Eddington rate) inside a cocoon of gas forming a
BH$^\star$, at the borders of which BLR clouds are ionized, and are surrounded by dense, excited gas (to level n=2) that produces absorptions in the broad lines and a strong Balmer break \citep{Naidu+25,Inayoshi+25,Asada+26}.

The radiation pressure from the disk then pushes the BLR and surrounding gas, disrupting the BH$^\star$ envelope, allowing the escape of the disk radiation towards the gas surrounding the BH$^\star$. The expansion of the BH$^\star$ envelope is supported by the blueshifted absorptions in the broad lines 
and the escape of accretion disk radiation is supported by the increased excitation of the NLR gas observed towards bins B4 and B5.

\begin{figure*}
\centering
\includegraphics[width=0.7\textwidth]{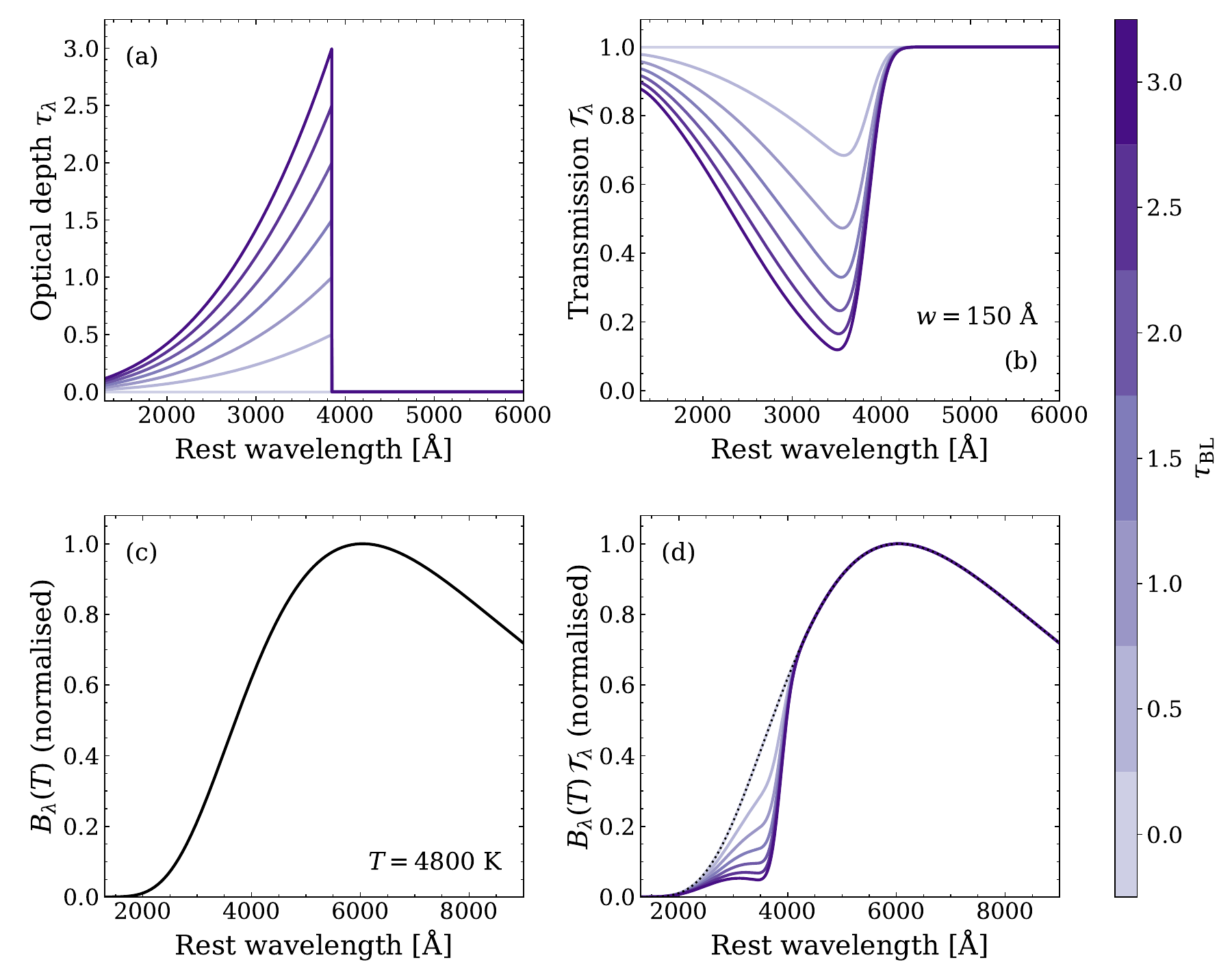}
\caption{Balmer absorption model for $\tau_{\rm BL}=0$--3, with $\lambda_e=3850$\,\AA\ and $w=150$\,\AA: (a) optical depth, (b) transmission, (c) blackbody of $T=4800$\,K, and (d) blackbody multiplied by the transmission (dotted: intrinsic blackbody).}

\label{fig:absorption}
\end{figure*}

\begin{figure*}[!hbtp] 
            \includegraphics[scale=.42]{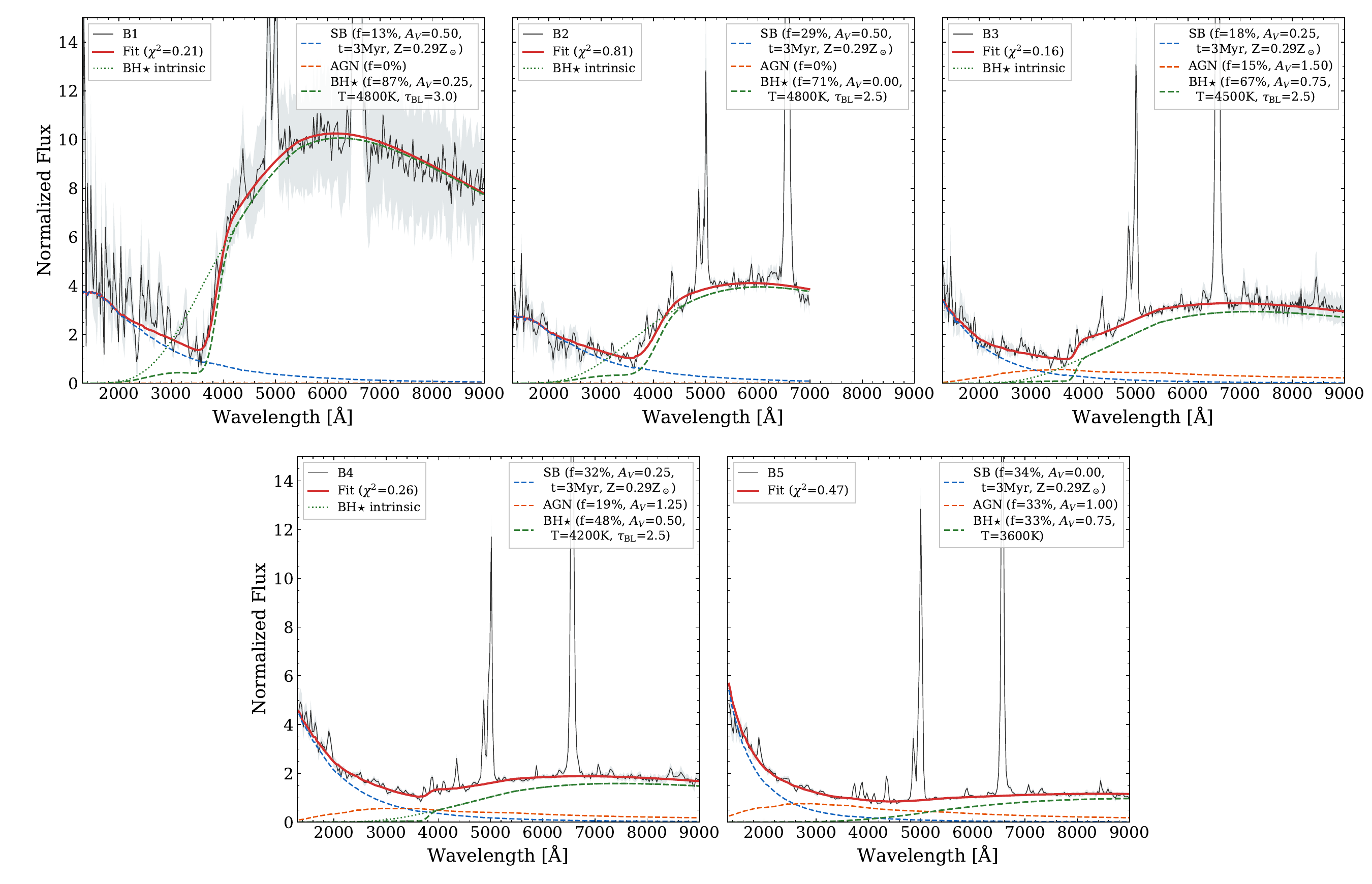}   
            \caption{Best-fit models to normalized mean spectra of bins B1--B5, showing (at the top right of each panel) the fractional contribution of the different components to the UV--optical spectra: Starburst (SB), Power-Law from an AGN and a Blackbody (from the BH$^\star$). Also listed: the reduced $\chi^2$ of the fit, reddening A$_V$ of each component, SB age and metallicity and BH$^\star$ temperature.}
            \label{fig:fits}
\end{figure*}


\begin{figure*}[h]
            \centering
            \includegraphics[width=\textwidth]{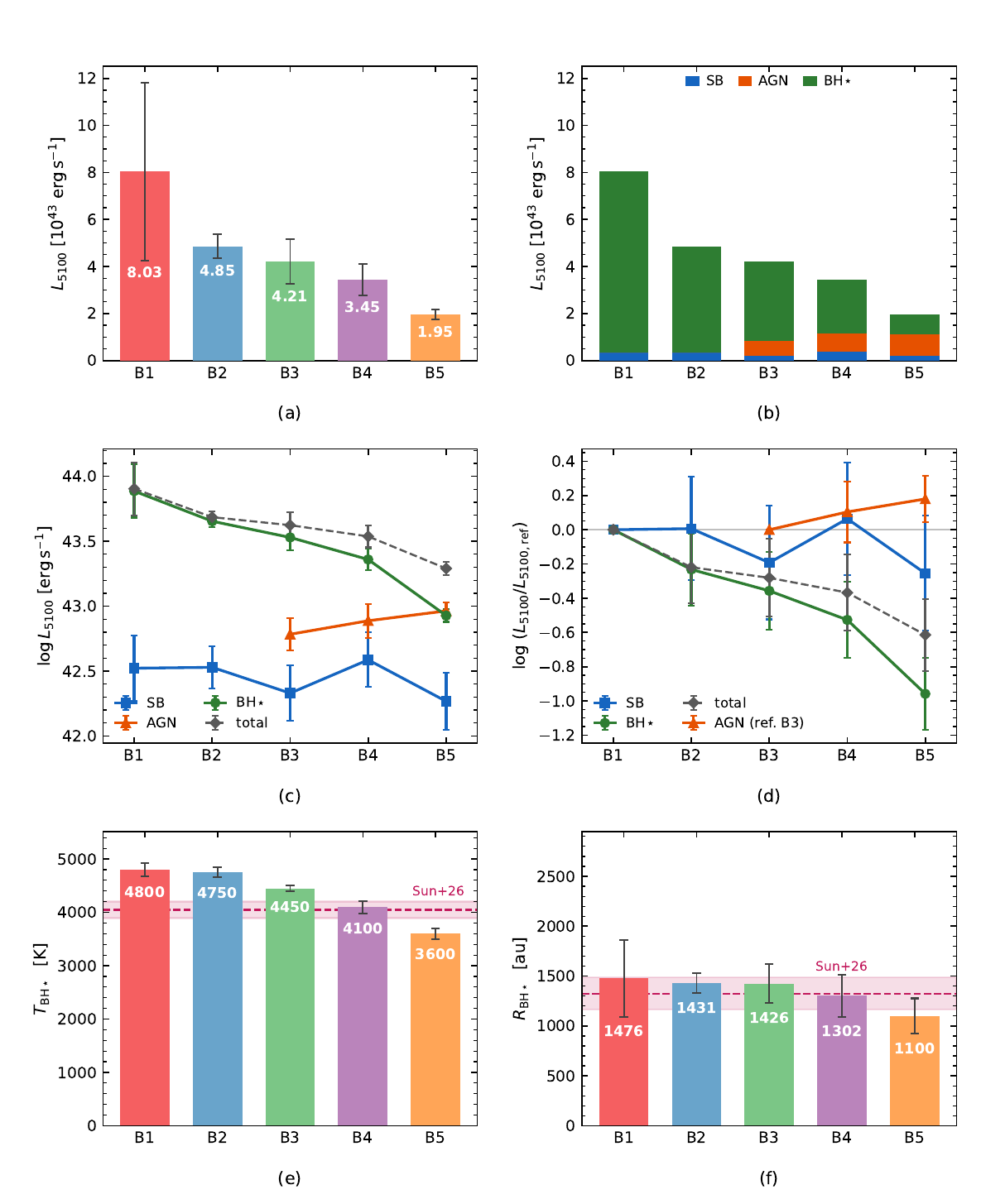}
            \caption{Properties of the three-component decomposition of the mean continua, from the strongest Balmer break (B1) to the weakest (B5): (a) total continuum luminosity $L_{5100}$; (b) its separation into the SB, AGN and BH$^\star$ components by their contribution, on the same scale; (c) the same components on a logarithmic scale; (d) same as (c) relative to B1 (to B3 for the AGN); (e) BH$^\star$ temperature; (f) BH$^\star$ photospheric radius, obtained from the blackbody relation between luminosity, temperature and radius. The temperature and radius are the median over the four stellar libraries. Dashed lines and shaded bands in (e) and (f) show the values derived by \citet{Sun+26} for the BH$^\star$ component.}
            \label{fig:properties}
\end{figure*}

\section{Modelling of the LRD Continuum}
\label{sec: modelling of LRD continuum}

In a recent work, \citet{Sun+26} have investigated the origin of LRD spectral continua using the same PRISM spectra. They adopted the assumption that the LRD spectra are a combination of a BH$^\star$ and host galaxy spectra, the latter assumed to be star-forming galaxies at similar redshifts to the LRDs. A second assumption was that the \oiii\ emission lines arise exclusively from the host galaxy, being unrelated to the BH$^\star$. The star-forming galaxies, selected from similar PRISM data to represent the host were chosen to match the \oiii\ luminosities of the LRDs. Subtracting the matched star-forming spectra from those of the LRDs, they have shown that the subtracted median LRD stack shows a rest-optical continuum resembling a blackbody SED with T$_{eff} \approx 4050$\,K, log(L$_{bol}) \approx$\,43.9\,erg\,s$^{-1}$, with an effective radius R$_{eff} \approx 1300$\,AU: the BH$^\star$. Similar decompositions of LRD spectral energy distributions into a host galaxy and a BH$^\star$ component were also performed by \citet{Barro+26} and \citet{Merida+26}.

\citet{Sun+26} have shown that different LRDs have different fractions of the BH$^\star$ component, from being dominant in sources like the Cliff, to cases in which the host galaxy is dominant.  Our grouping of the spectra in different bins (B1--B5) reflects their findings: the bin B1 comprises the galaxies with the highest contribution of the BH$^\star$ component; then the contribution from this component decreases successively along bins B2, B3, B4 and B5.

Another recent study of the LRD stellar population is that of \citet{Perez-Gonzalez+26}, who also used PRISM spectra of LRDs but including also MIRI photometry. They have separated the LRDs in 4 ``classes" according to the ratio L5100/L2500, that is similar to our F5500$_{\mathrm{N}}$ bins (although we have opted for 5 bins instead of 4). \citet{Merida+26} also model the continuum of a sample of $\approx$80\,LRDs including also an AGN continuum in the models. But in both these papers, they argue that the differences among the different LRD types are due to diversity among the LRD spectra.

Here our approach is different: we consider that the signatures of expansion, decreasing occurrence of absorption in the broad lines and fading of the BH$^\star$ envelope, together with the increased excitation of the narrow-line gas along the sequence B1 to B5 are the result of a transition from a BH$^\star$-dominated phase to an AGN-dominated phase. The narrow emission lines and their excitation do not originate in gas at the galaxy, but are instead ionized and excited by the accretion disk radiation that escapes the BH$^\star$ cocoon as it expands and fades. We now investigate this possibility via spectral synthesis of the continuum.


\subsection{Spectral models for the continuum: three components and a Balmer break}

Our approach is to perform a spectral fitting  that explicitly accounts for the possible contributions of three components to the continuum: (i) the stellar population of the AGN host galaxy;
 (ii) a BH$^\star$ component with a spectral shape represented by a blackbody whose temperature is left free to vary; (iii) an AGN accretion-disk continuum, motivated by the presence of highly ionized gas in a NLR. An additional component (iv) is dense gas producing a Balmer break, also evidenced by the absorptions in the broad lines.


\subsubsection{\it Starburst component} 

Star formation is frequently observed in the nuclear regions of local-Universe AGN \citep[e.g.][]{SB00, SB01, SB05, SB12, Gatto+25,Riffel+09,Riffel+22,Riffel+23,Riffel+24,Riffel+26}. Consequently, this contribution must be included when modelling AGN. 

Our baseline fits, presented in Fig.\,\ref{fig:fits} and Table \ref{tab:params_sb99}, use Starburst99 \citep{Leitherer99} spectra for instantaneous-burst populations, adopting a \citet{Salpeter55} initial mass function (IMF) and \citet{Bertelli94} isochrones. To check that our conclusions do not depend on this specific set of stellar population models, we repeated the fitting with three other commonly used libraries: BC03 \citep{Bruzual2003} with a \citet{Salpeter55} IMF and \citet{Bertelli94} isochrones, FSPS \citep{Conroy2009,Conroy2010} with a \citet{Salpeter55} IMF and \citet{Girardi2000} isochrones, and the M05 \citep{Maraston2005} models adopting a \citet{Salpeter55} IMF. Given the constraints of each grid, the models available are as follows: Starburst99 at ages 1, 3, 5, 10, 20 and 50\,Myr for $Z=0.004$; BC03 at ages 1, 10 and 50\,Myr for $Z=0.0001$, 0.0004, 0.004 and 0.008; FSPS at ages 1, 3.2, 5, 10 and 20\,Myr for $Z=0.0039$; and M05 at ages 10, 30 and 50\,Myr for $Z=0.0004$ and 0.010. We compare the results of the fits from all four libraries in Table\,\ref{tab:params_all} in the Appendix.

\subsubsection{\it AGN component:} 

We modeled the accretion-disk continuum as a power law, $F_\lambda \propto \lambda^{-7/3}$, which provides a good approximation to XSPEC accretion-disk models for a SMBH with mass $\approx 10^7\,{\rm M}_\odot$ and Eddington ratios in the range $0.1 \le \lambda_{\rm Edd} \le 0.4$ \citep{Done12, Jin23}. These accretion properties have been shown to be consistent with LRD spectra \citep[e.g.][]{Greene24, Matthee24, Akins24}.

\subsubsection{\it Standard Blackbody component} 

Following \citet{Sun+26}, we represent the BH$^\star$ spectrum by that of a simple blackbody, i.e. the Planck function expressed in wavelength space:

\begin{equation}
F_{\lambda}(\lambda, T) = B_{\lambda}(T) =
\frac{2hc^{2}}{\lambda^{5}}\,
\frac{1}{e^{\left(\frac{hc}{\lambda k_{\rm B} T}\right)} - 1},
\end{equation}

\noindent where $h$ is the Planck constant, $c$ the speed of light, $k_{\rm B}$ the Boltzmann constant, and $T$ the effective temperature, which is a free parameter explored in the range $3000 \le T\,[{\rm K}] \le 5000$. \citet{deGraaff+25b} adopt instead a modified blackbody, in which an additional power-law term $(\lambda_{\rm ref}/\lambda)^{\beta}$ steepens the Planck spectrum. \citet{Sun+26} argue that the extra freedom of that description may be compensating for the host-galaxy contribution, which we explicitly account for with the starburst component. We therefore adopt the simple blackbody spectrum, which, in addition, has fewer free parameters than the modified one.

\subsubsection{The Balmer break}\label{sec:balmer_break}

We attribute the sharp Balmer break of the mean spectra to bound-free absorption by dense gas with excited hydrogen in the
$n=2$ level surrounding the BH$^\star$ \citep[e.g.][]{Inayoshi+25,deGraaff+25,Ji+25}. 
The spectrum of the absorbed BH$^\star$ component can be expressed as:
\begin{equation}
F_\lambda(\lambda,T) = B_\lambda(T)\,\mathcal{T}_\lambda,
\label{eq:bh_abs}
\end{equation}
i.e. the blackbody of Eq.~(1) multiplied by the transmission $\mathcal{T}_\lambda$ of the absorbing gas. The optical depth of the gas is $\tau_\lambda=\tau_{\rm BL}(\lambda/\lambda_e)^3$ blueward of the edge
($\lambda<\lambda_e$) and zero redward of it, where $\tau_{\rm BL}$ is the optical depth at the Balmer limit (or edge)
and $\lambda_e$ the effective edge wavelength. The transmission is $e^{-\tau_\lambda}$ convolved with a Gaussian of width $\sigma=(30^2+w^2)^{1/2}$\,\AA, where 30\,\AA\ is the PRISM resolution and $w$ the intrinsic width of the edge,
produced by merging of the optically thick high-order Balmer lines in dense gas. As shown in
Fig.~\ref{fig:absorption}, $\tau_{\rm BL}$ sets the depth of the break and $w$ its sharpness, while the optical
continuum remains unchanged.

\subsubsection{\it Reddening} 

Rather than using the standard approach of a single dust screen in the foreground to apply a reddening value to all components combined \citep[e.g.][]{CidFernandes+05,Riffel+09}, we allowed each component to be fitted with its own reddening. The observed span of Balmer decrements, $4 \le \mathrm{H}\alpha/\mathrm{H}\beta \le 18$, implies a visual extinction of $1 \le A_V \le 6$. We therefore adopted this interval as an upper limit on the reddening permitted for the SB and BH$^\star$ components, which were allowed to vary freely over $0 \le A_V \le 6$, ensuring that the fit is not compelled to redden a component that does not need it. For the AGN component, we imposed a tighter constraint $A_V^{AGN} \ge A_V^{BH} + A_V^{SB} $, since it is expected to be in the very inner region of the LRD, and therefore it is subject to more obscuration. We used an SMC-like extinction curve, commonly assumed to reproduce the reddening observed in luminous AGN \citep{Gordon24}.

\subsubsection{\it Fitting procedure}
\label{sec:fitting}

The mean spectra were fitted in the spectral interval 1300--9000\,\AA\ (1300--7000\,\AA\ for B2), with the emission lines masked and the uncertainties given by the standard error of the mean spectrum. The non-linear parameters were explored on a grid: the starburst age and metallicity Z, the reddening of each component ($0\le A_V\le6$, in steps of 0.25\,mag), the BH$^\star$ temperature ($3000\le T\le5000$\,K, in steps of 100\,K) and the Balmer absorption parameters ($0\le\tau_{\rm BL}\le8$, in steps of 0.5; $3646\le\lambda_e\le4000$\,\AA; $0\le w\le250$\,\AA).
At each grid point, the amplitudes of the components, normalised at $\lambda_{\rm ref}=3540$\,\AA, were obtained by non-negative least squares (NNLS), and the best fit is the one that minimises the $\chi^2$. The $\chi^2$ values quoted in Fig.\,\ref{fig:fits} and in Tables\,\ref{tab:params_sb99} and \ref{tab:params_all} are reduced values, i.e. divided by the number of degrees of freedom. The need for each component was assessed using the Bayesian Information Criterion, ${\rm BIC}=\chi^2/s^2+k\ln N$, where $s^2$ is the minimum reduced $\chi^2$ of the bin, $k$ denotes the number of free parameters and $N$ the number of fitted pixels, comparing fits with and without that component; the comparison with the model of \citet{Sun+26} is given in Table\,\ref{tab:bic} of the Appendix.

The fits were carried out with \textsc{lrd-fitter}, a graphical tool we developed for the modeling of LRD spectra and
make publicly available\footnote{\url{https://github.com/sureshparekh/LRD-fitting}}. The tool removes emission lines and
outlying pixels by iterative sigma clipping, traces the continuum, and performs the spectral synthesis interactively:
components can be added or removed individually, the BH$^\star$ can be a simple or a modified blackbody, and any of
twelve reddening laws can be applied \citep[e.g.][]{Gordon24,Cardelli89,Calzetti00,Prevot84}, with the four stellar
population libraries (Starburst99, BC03, FSPS and M05) and the ranges and grid spacings of all parameters set by the
user. The Balmer absorption of Sect.~\ref{sec:balmer_break} is included in the public version of the tool, allowing the
Balmer breaks of LRDs to be modeled together with the BH$^\star$, SB and AGN components.\\

\begin{figure*}[t]
    \centering
    \ifaasinteractive\begin{interactive}{animation}{LRD_anim/LRD_evolution.mp4}\fi
    \includegraphics[width=\textwidth]{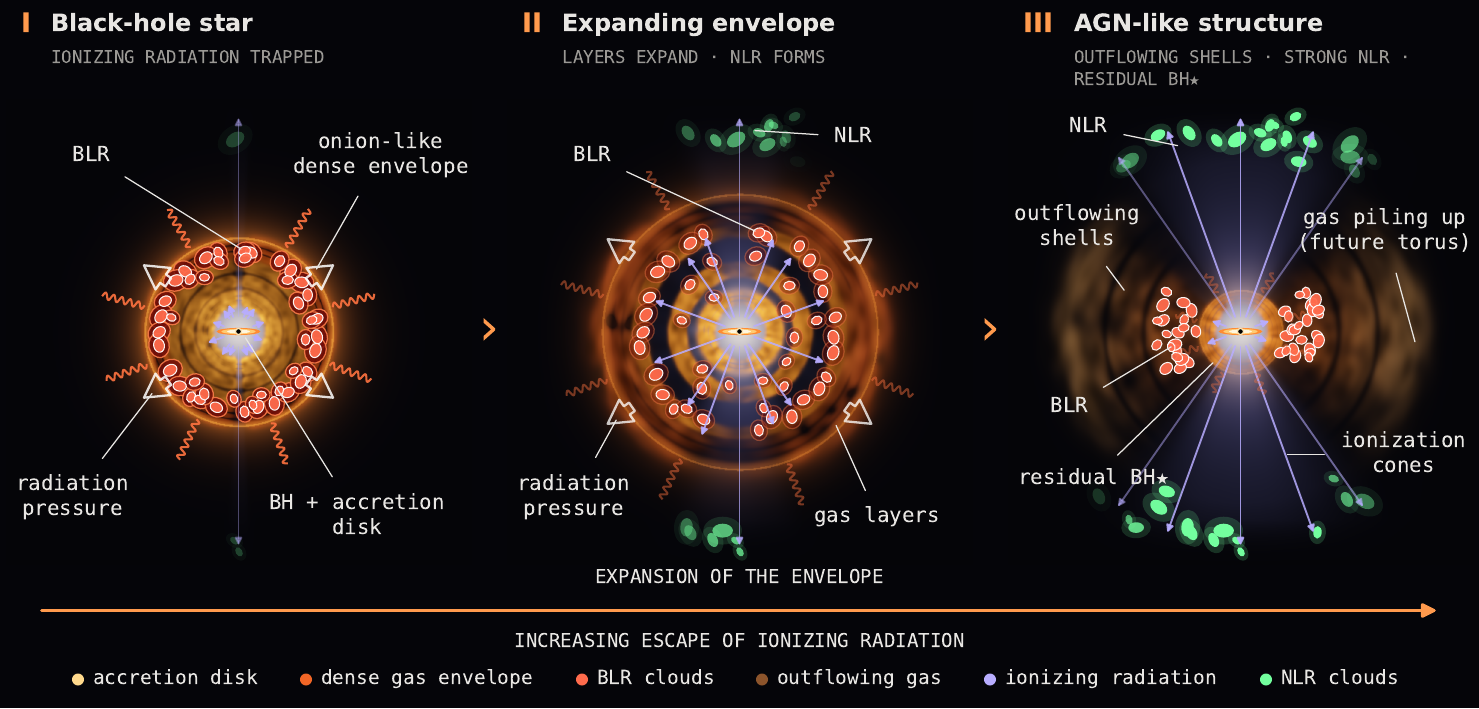}
    \ifaasinteractive\end{interactive}\fi
    \caption{AI-assisted (Claude) schematic illustration and movie (meridional cut, not to scale) of three phases of our evolutionary scenario (see text), in an ``onion-shell'' picture: (I) black-hole star: the accretion disk is buried in concentric layers of dense gas that thermalize its radiation, the outermost layer being the blackbody-like photosphere; the BLR clouds, located close to the photosphere, are wrapped in dense gas, producing Balmer absorption; a minimal leak of ionizing photons through narrow openings lights a few NLR clouds; (II) expanding envelope: radiation pressure pushes the gas layers and the BLR clouds outwards, and ionizing photons escape through openings, building the NLR; (III) AGN-like structure: a continuation of phase II, in which the outer layers keep flowing out as progressively thinner and fainter shells, filling the region between the innermost layer and the outer border of the structure, where the outflowing gas piles up and may later form a torus, which is not yet opaque, so that the broad lines remain visible; the innermost layer survives as a smaller and cooler residual BH$^\star$ that still contributes to the continuum, so that the source is not yet a standard AGN; the BLR lies between this residual BH$^\star$ and the outflowing shells, and the ionizing radiation escaping through the wide polar openings powers a stronger NLR. The arrow at the bottom indicates the direction of the sequence, with the expansion of the envelope and the increasing escape of ionizing radiation. An animated version of this figure, running continuously from phase I to phase III and pausing at each phase ($\approx$\,10\,s), is available at \href{https://www.if.ufrgs.br/saffary/lrd/LRD_evolution.mp4}{LRD\_evolution.mp4}.}
    \label{fig:scenario}
\end{figure*}

\section{Results and discussion}
\label{sec:discussion}

The results of the fits to the mean spectra from bins B1 to B5 are shown in Fig.\,\ref{fig:fits} and the resulting parameters are listed in Table\,\ref{tab:params_sb99} for the Starburst99 (SB99) models, adopted as our baseline. As a comparison, Table\,\ref{tab:params_all}, in the Appendix, shows the same parameters for each of the four stellar population libraries. These tables report, for each of the B1--B5 bins: the reduced $\chi^2$ of the fit, the fractional contribution of the SB, BH$^\star$ and AGN components calculated over the UV-optical spectral interval, the reddening $A_V$ of each component, the age and metallicity of the best-fit stellar population, the BH$^\star$ temperature, and the parameters of the Balmer absorption ($\tau_{\rm BL}$, $\lambda_e$ and $w$; Sect.\,\ref{sec:balmer_break}). The results for the four stellar libraries agree closely: the component fractions typically differ by a few percent (at most $\approx12$\%), and the BH$^\star$ temperatures are the same to within $\approx300$\,K in all bins.

\onecolumngrid
\begin{table}[H]
\hsize=\textwidth\columnwidth=\textwidth\linewidth=\textwidth
\centering
\caption{Best-fit parameters of the synthesis of the mean spectra of bins B1--B5 with SB99 models. $\chi^2$: reduced $\chi^2$ of the fit; $f$: light fraction of each component in the fitted range; Age and metallicity $Z$ of the Starburst; $\tau_{\rm BL}$: optical depth at the effective edge wavelength $\lambda_e$; $w$: edge smoothing width (Sect.\,\ref{sec:balmer_break}). Results for the other stellar libraries are given in Table~\ref{tab:params_all}.}
\label{tab:params_sb99}
\centering
\begin{tabular}{lrrrrrrrrrrrrr}
\hline\hline
Bin & $\chi^2$ & $f_{\rm SB}$ & $f_{\rm BH\star}$ & $f_{\rm AGN}$ & $A_V^{\rm SB}$ & $A_V^{\rm BH\star}$ & $A_V^{\rm AGN}$ & Age & $Z$ & $T_{\rm BH\star}$ & $\tau_{\rm BL}$ & $\lambda_e$ & $w$ \\
 & & (\%) & (\%) & (\%) & (mag) & (mag) & (mag) & (Myr) & & (K) & & (\AA) & (\AA) \\
\hline
B1 & 0.21 & 13 & 87 & 0 & 0.50 & 0.25 & -- & 3 & 0.0040 & 4800 & 3.0 & 3850 & 150 \\
B2 & 0.81 & 29 & 71 & 0 & 0.50 & 0.00 & -- & 3 & 0.0040 & 4800 & 2.5 & 4000 & 250 \\
B3 & 0.16 & 18 & 67 & 15 & 0.25 & 0.75 & 1.50 & 3 & 0.0040 & 4500 & 2.5 & 3850 & 75 \\
B4 & 0.26 & 32 & 48 & 19 & 0.25 & 0.50 & 1.25 & 3 & 0.0040 & 4200 & 2.5 & 3800 & 75 \\
B5 & 0.47 & 34 & 33 & 33 & 0.00 & 0.75 & 1.00 & 3 & 0.0040 & 3600 & 0.0 & -- & -- \\
\hline
\end{tabular}
\end{table}
\twocolumngrid

The BH$^\star$ component dominates the UV-optical continuum in bin B1, where it contributes $\approx87\%$, and its contribution decreases steadily along the sequence, to $\approx70\%$ in B2 and B3, $\approx50\%$ in B4 and $\approx33\%$ in B5. The stellar population shows the opposite behaviour, rising from $\approx13\%$ in B1 to $\approx34\%$ in B5. The accretion disk is not required in bins B1 and B2, first appearing in B3 with a contribution of $\approx15\%$, that grows to $\approx19\%$ in B4 and $\approx33\%$ in B5, with a reddening that decreases from $A_V=1.5$ in B3 to 1.25 in B4 and 1.0 in B5. The reddening of the fitted components (A$_V \le$\,1.5\,mag) is lower than that implied by the Balmer decrements under Case B (1$\le$A$_V \le 6$; Sec.\,\ref{sec:emission lines}). This supports the view that the high H$\alpha$/H$\beta$ ratios of LRDs are driven mainly by collisional excitation and radiative transfer in the dense gas surrounding the BLR \citep {deGraaff+25b,Rusakov+26}, the same gas that produces the Balmer break and the absorptions, rather than by dust.

The BH$^\star$ temperature decreases along the sequence, from $T\approx4800$\,K in B1 and B2 to 4500\,K in B3, 4200\,K in B4 and 3600\,K in B5. The abrupt Balmer break of bins B1 to B4 is reproduced by the absorption of the BH$^\star$ continuum by dense gas with hydrogen in the $n=2$ level (Sect.\,\ref{sec:balmer_break}), with an optical depth that decreases from $\tau_{\rm BL}=3$ in B1 to 2.5 in B2--B4, while no absorption is required in B5. The effective edge is at $\lambda_e\approx3800$--4000\,\AA, redward of the Balmer limit, as expected when the high-order Balmer lines merge with the edge in dense gas \citep{Inayoshi+25}. This decrease of the optical depth from B1 to B5 parallels the decrease of the Balmer break strength (F5500$_N$) and of the incidence of absorptions in the broad lines (Sect.\,\ref{sec:absorptions}), supporting that both are produced by the same dense gas, which becomes thinner along the sequence.


The statistical significance of each component was assessed with the Bayesian Information Criterion, comparing the best fits with and without it, with $\Delta{\rm BIC}>10$ taken as decisive evidence in favour of the component \citep{Kass+95}. For SB99, the BH$^\star$ is required in all bins ($\Delta{\rm BIC}\geq132$) and the Balmer absorption in B1--B4 ($\Delta{\rm BIC}=21$--476), but not in B5 ($\Delta{\rm BIC}=-1$), where the dense gas is no longer present. The AGN is required in B3--B5 ($\Delta{\rm BIC}=16$--112) but not in B1 and B2, where the accretion disk is still buried, while the SB is decisively required in B1 and B2 ($\Delta{\rm BIC}>460$). Our fits are decisively preferred over the SB\,+\,BH$^\star$ model of \citet{Sun+26} in all bins and for all four libraries ($\Delta{\rm BIC}=21$--476; Table\,\ref{tab:bic}), and reproduce the mean spectra within their uncertainties (reduced $\chi^2=0.16$--0.86). Similar results, with only minor differences, are obtained with the other stellar population libraries, showing that our results do not depend on the choice of SSP models.

The temperatures we have obtained for the BH$^\star$, 3600--4800\,K, bracket that obtained by \citet{Sun+26}, of T$\,\approx4050$\,K, which lies between our values for B4 and B5. To express the synthesis results in luminosity, we scaled the best-fit model of each bin to the spectrum of each of its LRDs over 4200--6800\,\AA\ and adopted the median of the resulting luminosities at 5100\,\AA\ (L5100) as representative of the bin; the L5100 of each component was obtained from its contribution to the model at 5100\,\AA.

We present in Fig.\,\ref{fig:properties} the total L5100 luminosity of each stack in panel (a), as well as the corresponding contribution of each component -- SB, BH$^\star$ and AGN in panel (b). In panel (c) we show the evolution of log(L5100) and of the contribution of each component along the sequence B1 to B5, while in panel (d) we show this evolution in terms of the initial value at B1 for the BH$^\star$ and SB component, and in terms of the initial value at B3 for the AGN component (as it only appears from B3 to later phases). The total L5100 decreases from $\approx8\times10^{43}$\,erg\,s$^{-1}$ in B1 to $\approx2\times10^{43}$\,erg\,s$^{-1}$ in B5, driven by the BH$^\star$, whose luminosity decreases by a factor of $\approx9$, while the AGN luminosity increases from B3 to B5 ($\approx0.6$--$0.9\times10^{43}$\,erg\,s$^{-1}$) and the SB luminosity remains approximately constant ($\approx0.2$--$0.4\times10^{43}$\,erg\,s$^{-1}$). In panel (e) we present the evolution of the BH$^\star$ temperature and in panel (f), the resulting evolution of its radius in Astronomical Units (au), using the relation between the luminosity, temperature and radius of a blackbody: the radius decreases from $\approx1500$\,au in B1 to $\approx1100$\,au in B5, comparable to the value of $\approx1300$\,au found by \citet{Sun+26}.

\section{Proposed scenario}
\label{sec:scenario}

From the results discussed above, combined with the properties and relations involving the emission lines, described in Secs.\,\ref{sec:emission lines} and \ref{sec:summary of properties}, we outline below a simple evolutionary scenario for the LRDs along the B1 to B5 bins, illustrated in Fig.\,\ref{fig:scenario}, that includes the link to a movie interpolating the evolution along the different phases.

\smallskip 
\noindent {\bf Phase I:}  
A gas cloud collapses onto a black hole, feeding it at a high Eddington ratio. The accretion disk is completely buried, so its radiation is absorbed and re-emitted by the optically thick envelope of a BH$^\star$. This envelope radiates approximately as a blackbody with temperature of \rredt{$\approx$\,4800\,K and radius of $\approx$\,1500\,au ($\approx7\times10^{-3}$\,pc; Fig.\,\ref{fig:properties})}. This is the brightest phase in the optical. Little radiation escapes through narrow openings among clumps at the borders of the BH$^\star$, identified with the BLR. This is supported by the fact that the BH$^\star$ radius is of the order of that of the BLR of an AGN with M$_{BH} \approx 10^7$\,M$_\odot$ \citep{Sun+26}. The gas densities are 10$^8$--10$^9$\,cm$^{-3}$, typical of a BLR. Absorptions from excited (to n=2) gas are seen at the BLR clouds at rest or slightly redshifted in the brightest sources, supporting that the envelope is optically thick and shows residual infall. There is little high ionization gas emission (e.g. \oiii, \neiii, etc), supporting that this gas is beyond the BH$^\star$ envelope and that little hard accretion disk radiation is escaping and reaching it.
This phase can be identified with the LRDs from bin B1, such as the Cliff, MOM and BT. Under the assumption that the 78 LRDs studied here represent a ``complete sample", as there are 5 members of this bin, this phase lasts $\approx 6\pm 3\%$ of the LRD ``lifetime" (Poisson uncertainty). Considering that absorptions at the systemic velocity or redshifted are seen only in the above three LRDs, this percentage -- time during which the BH$^\star$ is not yet expanding --  may be even lower, $\approx 4$\%. \rredt{These fractions assume that our sample is complete and that LRDs form at a constant rate along the sequence; as our S/N selection at 5500\,\AA\ favours sources with a strong optical continuum, B1 is, if anything, over-represented, which would make phase I even shorter. We also note that the bins comprise different objects, not the same objects observed at different times.} 

\citet{Perez-Gonzalez+26} argue that the LRD phase lasts at most $\approx$\,20\,Myr, on the basis of number-density arguments and their SED-fitting analysis. If 20\,Myr corresponds to the whole evolutionary sequence from B1 to B5, the reddest and most luminous phase in the optical, B1, is very short, lasting from $\approx$\,0.8\,Myr to $\approx$\,1.2\,Myr.  

\smallskip

\noindent {\bf Phase II:} Radiation pressure from the accretion disk inflates the BH$^\star$ envelope and pushes the BLR against the surrounding gas, so that absorption lines from this gas 
are seen in blueshift. This supports also that this phase is still optically thick, as we are seeing only clouds coming towards us. Radiation from the accretion disk begins to leak more through openings in the structure, ionizing the gas and producing increased emission of high ionization lines such as \oiii\ and \neiii\ in a growing NLR. \rredt{As the outer layers are pushed outwards they become optically thin, so that the photosphere -- the surface where $\tau\approx1$ -- does not follow the expanding gas: the fitted BH$^\star$ radius remains approximately constant from B1 to B3 (Fig.\,\ref{fig:properties}f), while the expanding gas is traced by the blueshifted absorptions.} 

This phase corresponds to bins B2 and B3. As there are 19 LRDs in these bins, this phase lasts $\approx 24\pm6\%$ of the LRD lifetime, corresponding to a duration of $\approx\,5$\,Myr.

\smallskip

\noindent{\bf Phase III:} As a continuation of phase II, the outer layers of the envelope keep flowing out as progressively thinner and fainter shells, while the innermost layer survives as a smaller and cooler residual BH$^\star$ (T$\approx$\,4200--3600\,K) that still contributes $\approx$ 48–33\% of the UV–optical continuum, so that the source is not yet a standard AGN. The BLR lies between this residual BH$^\star$ and the outflowing shells. Radiation from the accretion disk, first detected in B3 ($\approx$ 15\%), contributes up to $\approx$\,33\% of the UV–optical continuum, and is partially obscured along the line of sight. Ionizing radiation escapes more freely through wide polar openings to build a full NLR. The outflowing gas may pile up at larger radii and, once beyond the dust sublimation radius, R$_{sub}\approx1.3$\,L$^{1/2}_{UV,46}$(T$_{sub}$/1500\,K)$^{-2.8}$\,pc \citep{Barvainis87}, i.e. $\approx$\,0.1\,pc for L$_{bol} \sim 10^{44}$ erg\,s$^{-1}$ (more than an order of magnitude beyond the BH$^\star$ radius), cool and later may form a dusty torus.
This phase corresponds to bins B4 and B5, that comprise the remaining $\approx$\,70\% of the sample, indicating that this phase lasts most of the LRD lifetime -- $\approx\,69\pm 9\%$ -- or $\approx$\,14\,Myr. \rredt{B4 is transitional, still retaining part of the dense gas ($\tau_{\rm BL}=2.5$) and a BH$^\star$ contribution of $\approx48$\%, while in B5 the Balmer absorption is no longer required.}

\smallskip


\rredt{\noindent{\bf Contribution from young stars:} Throughout all phases, the contribution from young stars is seen mainly in the UV spectra and does not seem to present significant evolution. It is well reproduced in all phases by a low-metallicity population ($Z=0.004\approx0.3\,Z_\odot$) with an age of $\approx$\,3\,Myr. Its relative contribution to the UV-optical spectra increases from $\approx\,13\%$ in bin B1 to $\approx\,34\%$ in bin B5, mainly due to the decrease in the contribution of the BH$^\star$ to the spectra. The constant age of the young stellar population along the sequence should not be read as a single burst that does not age. First, the bins are stacks of different objects rather than the same objects observed at different times; what the fits show is that, at every phase, the UV continuum is dominated by very young (O and B) stars. Second, the age is poorly constrained: all four libraries select their youngest, or nearly youngest, model (1\,Myr for BC03 and FSPS, 3\,Myr for SB99 and 10\,Myr for M05, whose youngest model is 10\,Myr; Table\,\ref{tab:params_all}), so the robust result is an age $\lesssim10$\,Myr in all bins. Third, a single instantaneous burst $\approx3$\,Myr old in B1 would be $\approx20$\,Myr old by B5, an age included in the SB99 grid but not selected by the fits, and its luminosity would have decreased substantially, particularly in the UV. Instead, the L5100 of the SB component remains approximately constant along the sequence ($\approx0.2$--$0.4\times10^{43}$\,erg\,s$^{-1}$). The SB component is decisively required in B1 and B2 and remains consistent with the UV continuum of B3–B5, where its contribution is an upper limit (L5100 $\le 0.4\times10^{43}$\,erg\,s$^{-1}$). We therefore interpret the young stellar component as tracing continuous, or recurrent, star formation during the LRD phase, possibly fed by the same gas reservoir that fuels the BH$^\star$.}

\smallskip

\noindent{\bf Theoretical studies supporting the evolutionary scenario:} Recent theoretical studies, like that of \citet{Begelman+26}, model LRDs as late-stage quasi-stars, predicting that the shedding of the envelope leads directly to a conventional broad-line AGN. 
\citet{Kido+25} have argued that the weakness of LRDs in X-rays and radio implies super-Eddington accretion, which becomes optically thick near the BH and later leads to powerful outflows.
\citet{Liu+26} also claim that radiation-driven, optically thick outflows are an inevitable outcome of high ``supercritical accretion" and apply a radiative-driven outflow model to self-consistently interpret the observed red continuum, broad-line FWHMs, the Balmer breaks and decrements within this framework.

\smallskip

\noindent{\bf Relation to Little Blue Dots:} Finally, there is the effect of inclination of the sources, that should play a role. \citet{Madau_Maiolino26} argue that LRDs are LBDs -- Little Blue Dots -- seen ``pole-on". LBD spectra are indeed similar to those of the ``bluest" LRDs (B4 and B5 bins), which comprise the majority of the LRDs. \citet{Geris+26} show this in a comparison of stacked spectra of a sample of 36 LRDs and LBDs that are also compared to stacked spectra of SDSS type 1 QSOs. They show that the three continuum stacks are similar, with that of LBDs being somewhat bluer and that of LRDs somewhat redder than the QSO continuum. The narrow-line ratios are also similar among the three samples, supporting their AGN nature, except for a displacement of the line ratios of LRDs and LBDs in diagnostic diagrams such as the BPT \oiii/H$\beta$ vs. [NII]/H$\alpha$ to lower [NII]/H$\alpha$ ratios due to the low metallicity of the gas in the early Universe.

The fact that most LBDs do not have absorptions in the broad lines and that their spectra are similar to those of our ``bluest" LRDs from bins B4 and B5 supports that they may indeed be late-stage LRDs seen ``pole-on", and/or a further evolutionary stage of the LRDs, when the whole BH$^\star$ envelope is shed \citep[e.g.][]{Sneppen+26}.

\section{Summary and Conclusions}
\label{sec:conclusion}

We have analyzed spectral properties of a sample of 78 LRDs, including the rest-frame UV-optical continuum and emission lines obtained from JWST PRISM spectra and measurements from \citet{deGraaff+25b}, identifying also the sources for which absorptions were measured in the broad permitted emission lines of H and He. 

We have grouped the spectra according to the strength of the optical continuum F5500$_{\mathrm{N}}=$F5500/F3646, which is a measure of the Balmer break strength, separating the 78 LRDs in 5 bins according to their \rredt{decreasing} F5500$_{\mathrm{N}}$ values from bin B1 to B5.

We have performed spectral synthesis of the UV-optical continuum, 
considering the presence of three components: besides the BH$^\star$ and SB components adopted in previous studies, we included the contribution of an AGN (accretion disk) continuum. In addition, we have included the presence of dense excited gas (n=2) via its optical depth at the Balmer break.

On the basis of the results from the synthesis, the correlations between F5500$_{\mathrm{N}}$ and emission-line properties -- in particular its inverse correlation with \oiii/H$\beta$, as well as the incidence of absorptions in the broad emission lines, we propose an evolutionary scenario to explain the sequence of spectra from B1 to B5.

In this scenario\rredt{, and assuming a complete sample for the lifetime fractions}, LRDs evolve from: (i) \rredt{Phase I (B1)}: an optically thick BH$^\star$ component dominates the UV-optical spectrum during $\approx 6 \pm3 \%$ of the LRD lifetime with a BLR at the border of its envelope surrounded by dense excited gas (n=2); little accretion disk radiation escapes through openings in the structure; (ii) \rredt{Phase II, transitional (B2--B3)}: lasts $\approx 24\pm6\%$ of the lifetime; the BH$^\star$ envelope is pushed out due to radiation pressure, and the accretion disk radiation leaks more and \rredt{ionizes} the surrounding gas, increasing the extent of a NLR\rredt{; the accretion-disk continuum is first detected in B3 ($\approx15\%$); as the BH$^\star$ envelope becomes more optically thin, the photosphere does not follow the expanding gas, so that the fitted BH$^\star$ radius does not increase (it decreases from $\approx1500$ to $\approx1100$\,au along the sequence), while its temperature drops from $\approx4800$ to $\approx3600$\,K}; (iii) \rredt{Phase III (B4--B5)}: lasts $\approx 69\pm9\%$ of the LRD lifetime; the envelope is further shed and angular momentum may flatten the remaining structure; the continuum of a partially obscured accretion disk \rredt{contributes increasingly to the spectra, up to $\approx33\%$ in B5, where the Balmer absorption is no longer required}; there is further escape of ionizing radiation that powers enhanced NLR emission with excitation characteristic of an AGN. \rredt{The gas shed by the envelope may later pile up to form a dusty torus, not yet opaque, as the broad lines remain visible. A young SB component is consistent with the UV continuum throughout the whole sequence, showing little evolution; it is required in B1--B2, while in B3--B5 it is degenerate with the AGN continuum in the UV.}

\smallskip

\noindent{\it Data Availability:} 
All data used in this work are publicly available through the DAWN JWST Archive (DJA; https://dawn-cph.github.io/dja/). The LRD catalogue used in this work is the compilation presented by \citet{deGraaff+25b}, which is publicly available at https://doi.org/10.5281/zenodo.17665942. We also release a table containing the information for each LRD used in this work, together with the measurements obtained from our analysis. This table is available at https://doi.org/10.5281/zenodo.22694532, and its contents are described in Table \ref{tab:data}.

Another contribution from this work is the program \textsc{lrd-fitter}, a graphical tool we developed for fitting the LRD spectra,
making it publicly available at \url{https://github.com/sureshparekh/LRD-fitting}.

\begin{acknowledgments}
The authors thank an anonymous referee who helped to improve the paper. TSB acknowledges support from CNPq, Proj. CNPq-309928/2023-0. BLCA acknowledges support from CAPES 88887.234479/2025-0. A. L. acknowledges support from the INAF GO grant 2023 ``Identifying ram pressure induced unwinding arms in cluster spirals'' (P.I. Vulcani).  RR acknowledges support from  Conselho Nacional de Desenvolvimento Cient\'{i}fico e Tecnol\'ogico  (CNPq, Proj. CNPq-445231/2024-6, 311223/2020-6, 404238/2021-1, and 310413/2025-7), Funda\c{c}\~ao de amparo \`{a} pesquisa do Rio Grande do Sul (FAPERGS, Proj. 19/1750-2 and 24/2551-0001282-6) and Coordena\c{c}\~ao de Aperfei\c{c}oamento de Pessoal de N\'{i}vel Superior (CAPES, 88881.109987/2025-01).  RAR acknowledges the support from the Conselho Nacional de Desenvolvimento Científico e Tecnológico (CNPq; Projects 303450/2022-3, and 403398/2023-1), the Coordenação de Aperfeiçoamento de Pessoal de Nível Superior (CAPES; Project 88887.894973/2023-00), and Fundação de Amparo à Pesquisa do Estado do Rio Grande do Sul (FAPERGS; Project 25/2551-0002765-9).

\end{acknowledgments}

%

\vspace{5mm}
\facilities{JWST}





\bibliography{sample631}{}
\bibliographystyle{aasjournal}



\appendix 

\section{Supplementary Tables and Figures}

This supplementary material comprises Table\,\ref{tab:data}, describing the contents of each column of the table \texttt{storchibergmann\_lrds\_2026.csv} released together with this paper; Table\,\ref{tab:absorption_references}, identifying the LRD spectra with absorptions in the broad emission lines and the corresponding references; Table\,\ref{tab:params_all}, listing the best-fit parameters of the spectral synthesis for the four stellar population libraries; and Table\,\ref{tab:bic}, comparing the Bayesian Information Criterion of our fits with that of the SB\,+\,BH$^\star$ model of \citet{Sun+26}.

The figures comprise Fig.\,\ref{fig:means}, showing the mean spectra of the stacks B1--B5, and Fig.\,\ref{fig:medians}, showing the mean and median L5100 values of the stacks from \citet{deGraaff+25b}.

\setcounter{figure}{0}
\setcounter{table}{0}
\renewcommand{\thefigure}{\thesection.\arabic{figure}}
\renewcommand{\thetable}{\thesection.\arabic{table}}

\begin{table*}[h]
\centering
\caption{Description of the contents of the table released together with this work.}
\label{tab:data}
\begin{tabular}{lll}
\hline \hline
Column name & Unit & Description \\
\hline
pid & --- & JWST program ID \\

filename & --- & DJA filename \\

z & --- & Spectroscopic redshift \\

norm\_factor & --- & Normalization factor: median of the spectra within the 3446--3646\,\AA\ spectral window \\

Ha\_Hb\_ratio & --- & Total (broad+narrow) H$\alpha$/H$\beta$ ratio\\

Ha\_Hb\_ratio\_err & --- & Uncertainty on the total H$\alpha$/H$\beta$ \\

logL5100 & $\log\,\mathrm{erg\,s^{-1}}$ &
Optical luminosity $\lambda L_{\lambda}$ at $\lambda = 5100$\,\AA\ \\

logL5100\_err & $\log\,\mathrm{erg\,s^{-1}}$ &
Uncertainty on $\log L_{5100}$ \\

OIII\_Hb  & --- &
Ratio between [O\,III] luminosity and H$\beta$ luminosity \\

OIII\_Hb\_err & --- &
Uncertainty on $L_{\rm [OIII]}/L_{\rm H\beta}$ \\

F5500N & --- &
Mean continuum flux measured around $5500$\,\AA\ on the normalized spectra\\

F5500N\_err & --- &
Uncertainty on the mean continuum flux at $5500$\,\AA\ \\

bin & --- &
Bin assigned for the spectra in this work (B1--B5) \\

absorption & --- & Flag indicating the presence of absorption features in the spectrum (True/False) \\

absorption\_ref & --- & Paper reference(s) reporting absorption features in the spectrum \\

\hline 
\end{tabular}
\end{table*}

\begin{table*}[h]
\centering
\caption{LRDs with reported absorption features and their corresponding references.}
\label{tab:absorption_references}
\begin{tabular}{lcccl}
\hline \hline
ID & RA & DEC & $z_{\rm spec}$ & Description \\
\hline
CAPERS-EGS-11585 & 214.89225 & 52.87740 & 6.70 & \citet{Rusakov+26}; \citet{Juodzbalis+26} \\

CAPERS-EGS-19799 & 214.92415 & 52.84905 & 4.22 &
\citet{Sneppen+26}\\

JADES-GDN-68797 & 189.22914 & 62.14619 & 5.04 &
\citet{Rusakov+26} \\

JADES-GDN-28074 & 189.06459 & 62.27382 & 2.27 &
\citet{Juodzbalis+24}; \citet{Juodzbalis+26} \\

JADES-GDS-204851 & 53.13859 & $-27.79025$ & 5.49 & \citet{Juodzbalis+26} \\

JADES-GDS-159717 & 53.09753 & $-27.90126$ & 5.07 & \citet{Juodzbalis+26} \\

MOM-UDS-150135 & 34.39748 & $-5.13512$ & 7.76 & MOM; \citet{Naidu+25} \\

RUBIES-EGS-42046 & 214.79537 & 52.78885 & 5.28 & \citet{Rusakov+26}; \citet{Juodzbalis+26} \\

RUBIES-EGS-55604 & 214.98303 & 52.95600 & 6.99 & \citet{Sneppen+26}; \citet{Juodzbalis+26} \\

RUBIES-UDS-40579 & 34.24420 & $-5.24587$ & 3.11 & \citet{Wang+25} \\

RUBIES-UDS-182791 & 34.21381 & $-5.08705$ & 4.72 & \citet{Juodzbalis+26} \\

RUBIES-UDS-154183 & 34.41075 & $-5.12966$ & 3.55 & Cliff; \citet{Ivey+26} \\

UNCOVER-13123 & 3.57983 & $-30.40157$ & 7.04 & BT;  \citet{Ji+25}; \citet{DEugenio+26} \\
\hline
\end{tabular}
\end{table*}

\begin{table}
\centering
\caption{Best-fit parameters for the four stellar population libraries. Columns as in Table~\ref{tab:params_sb99}.}
\label{tab:params_all}
\begin{tabular}{llrrrrrrrrrrrrrr}
\hline\hline
Library & Bin & $\chi^2$ & $f_{\rm SB}$ & $f_{\rm BH\star}$ & $f_{\rm AGN}$ & $A_V^{\rm SB}$ & $A_V^{\rm BH\star}$ & $A_V^{\rm AGN}$ & Age & $Z$ & $T_{\rm BH\star}$ & $\tau_{\rm BL}$ & $\lambda_e$ & $w$ \\
 &  & & (\%) & (\%) & (\%) & (mag) & (mag) & (mag) & (Myr) & & (K) & & (\AA) & (\AA) \\
\hline
SB99 & B1 & 0.21 & 13 & 87 & 0 & 0.50 & 0.25 & -- & 3 & 0.0040 & 4800 & 3.0 & 3850 & 150 \\
SB99 & B2 & 0.81 & 29 & 71 & 0 & 0.50 & 0.00 & -- & 3 & 0.0040 & 4800 & 2.5 & 4000 & 250 \\
SB99 & B3 & 0.16 & 18 & 67 & 15 & 0.25 & 0.75 & 1.50 & 3 & 0.0040 & 4500 & 2.5 & 3850 & 75 \\
SB99 & B4 & 0.26 & 32 & 48 & 19 & 0.25 & 0.50 & 1.25 & 3 & 0.0040 & 4200 & 2.5 & 3800 & 75 \\
SB99 & B5 & 0.47 & 34 & 33 & 33 & 0.00 & 0.75 & 1.00 & 3 & 0.0040 & 3600 & 0.0 & -- & -- \\
\hline
BC03 & B1 & 0.21 & 12 & 88 & 0 & 0.50 & 0.25 & -- & 1 & 0.0004 & 4900 & 3.0 & 3850 & 150 \\
BC03 & B2 & 0.79 & 26 & 74 & 0 & 0.50 & 0.00 & -- & 1 & 0.0001 & 4900 & 2.0 & 4000 & 250 \\
BC03 & B3 & 0.16 & 18 & 68 & 15 & 0.25 & 0.75 & 1.50 & 1 & 0.0004 & 4500 & 2.0 & 3800 & 75 \\
BC03 & B4 & 0.26 & 31 & 48 & 21 & 0.25 & 0.50 & 1.25 & 1 & 0.0001 & 4200 & 2.0 & 3800 & 0 \\
BC03 & B5 & 0.48 & 33 & 33 & 34 & 0.00 & 0.75 & 1.00 & 1 & 0.0004 & 3600 & 0.0 & -- & -- \\
\hline
FSPS & B1 & 0.21 & 13 & 87 & 0 & 0.50 & 0.00 & -- & 1 & 0.0039 & 4600 & 3.0 & 3850 & 150 \\
FSPS & B2 & 0.86 & 28 & 72 & 0 & 0.50 & 0.00 & -- & 1 & 0.0039 & 4700 & 2.0 & 4000 & 250 \\
FSPS & B3 & 0.16 & 17 & 69 & 14 & 0.25 & 0.50 & 1.25 & 1 & 0.0039 & 4400 & 2.0 & 3850 & 75 \\
FSPS & B4 & 0.26 & 29 & 49 & 22 & 0.25 & 0.25 & 1.00 & 1 & 0.0039 & 4000 & 2.0 & 3800 & 0 \\
FSPS & B5 & 0.49 & 27 & 34 & 39 & 0.00 & 0.50 & 0.75 & 1 & 0.0039 & 3400 & 0.0 & -- & -- \\
\hline
M05 & B1 & 0.21 & 14 & 86 & 0 & 0.50 & 0.25 & -- & 10 & 0.0004 & 4800 & 4.0 & 3850 & 150 \\
M05 & B2 & 0.80 & 32 & 68 & 0 & 0.50 & 0.00 & -- & 10 & 0.0004 & 4700 & 3.0 & 4000 & 250 \\
M05 & B3 & 0.16 & 21 & 68 & 10 & 0.25 & 0.50 & 1.50 & 10 & 0.0004 & 4400 & 2.5 & 3900 & 150 \\
M05 & B4 & 0.27 & 38 & 50 & 12 & 0.25 & 0.25 & 1.25 & 10 & 0.0004 & 4000 & 1.5 & 4000 & 250 \\
M05 & B5 & 0.47 & 39 & 34 & 27 & 0.00 & 0.75 & 1.00 & 10 & 0.0004 & 3600 & 0.0 & -- & -- \\
\hline
\end{tabular}
\par\vspace{2pt}
{\footnotesize $A_V^{\rm AGN}$ is undefined where the AGN component is not included ($f_{\rm AGN}=0$); $\lambda_e$ and $w$ are undefined where no absorption is required ($\tau_{\rm BL}=0$).}
\end{table}

\begin{table}
\centering
\caption{Bayesian Information Criterion of the fits for each stellar population library and bin. $\Delta{\rm BIC}={\rm BIC}(\mbox{SB+BH}^\star)-{\rm BIC}(\mbox{model})$, where SB+BH$^\star$ is the model of \citet{Sun+26} and positive values favour the listed model (see Sect.\,\ref{sec:discussion}).}
\label{tab:bic}
\begin{tabular}{llcr}
\hline\hline
Library & Bin & Model & $\Delta{\rm BIC}$ \\
\hline
SB99 & B1 & SB+BH$^\star$+abs & 380.8 \\
SB99 & B2 & SB+BH$^\star$+abs & 476.2 \\
SB99 & B3 & SB+BH$^\star$+AGN+abs & 219.7 \\
SB99 & B4 & SB+BH$^\star$+AGN+abs & 31.4 \\
SB99 & B5 & SB+BH$^\star$+AGN & 112.3 \\
\hline
BC03 & B1 & SB+BH$^\star$+abs & 380.9 \\
BC03 & B2 & SB+BH$^\star$+abs & 469.8 \\
BC03 & B3 & SB+BH$^\star$+AGN+abs & 214.1 \\
BC03 & B4 & SB+BH$^\star$+AGN+abs & 21.5 \\
BC03 & B5 & SB+BH$^\star$+AGN & 115.3 \\
\hline
FSPS & B1 & SB+BH$^\star$+abs & 385.3 \\
FSPS & B2 & SB+BH$^\star$+abs & 472.9 \\
FSPS & B3 & SB+BH$^\star$+AGN+abs & 237.3 \\
FSPS & B4 & SB+BH$^\star$+AGN+abs & 34.6 \\
FSPS & B5 & SB+BH$^\star$+AGN & 101.3 \\
\hline
M05 & B1 & SB+BH$^\star$+abs & 366.7 \\
M05 & B2 & SB+BH$^\star$+abs & 446.3 \\
M05 & B3 & SB+BH$^\star$+AGN+abs & 176.8 \\
M05 & B4 & SB+BH$^\star$+AGN+abs & 35.9 \\
M05 & B5 & SB+BH$^\star$+AGN & 125.4 \\
\hline
\end{tabular}
\end{table}

\begin{figure*}[h]
            \centering
            \includegraphics[width=\textwidth]{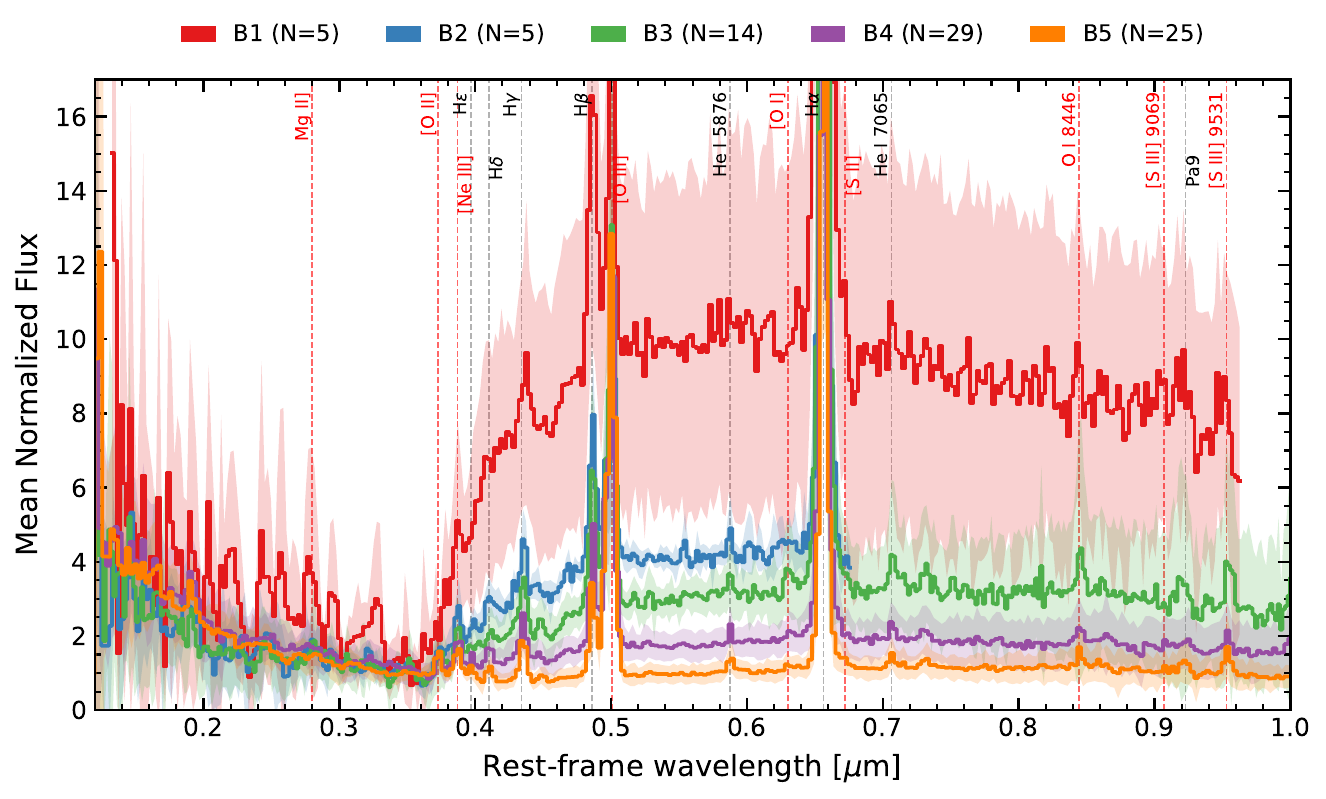}    
            \caption{Mean spectral distributions of the LRDs from the bins B1--B5, from top to bottom.
            }
            \label{fig:means}
\end{figure*} 

\begin{figure*}[h]
            \centering
            \includegraphics[width=0.45\textwidth]{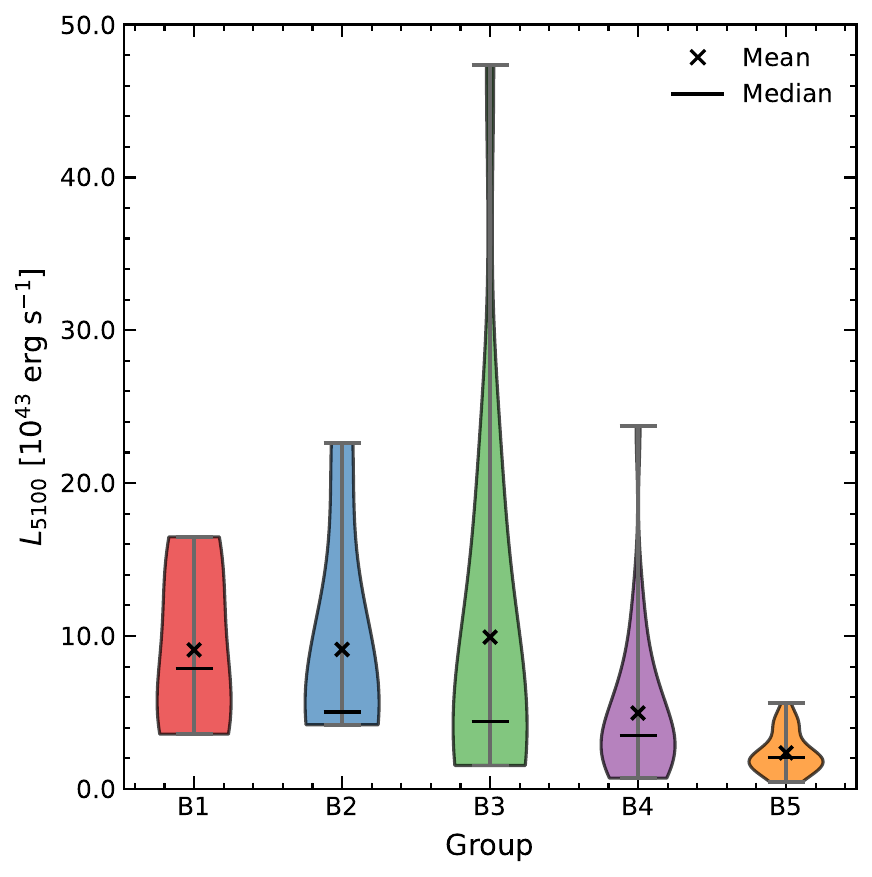}
            \includegraphics[width=0.45\textwidth]{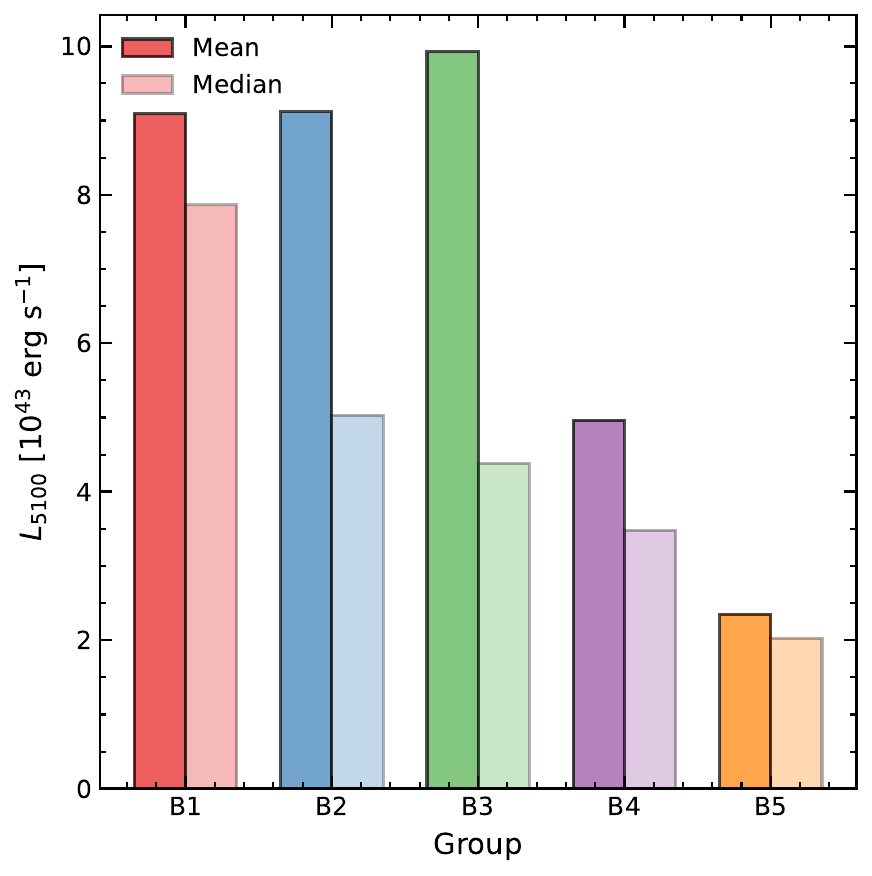}
            \caption{Distribution of $L_{5100}$ values (from \citet{deGraaff+25b}) for each group. \textit{Left:} Violin plots showing the data distribution, with black horizontal bars and crosses indicating the median and mean values, respectively. \textit{Right}: Bar plot showing more clearly the mean and median values. Different colors identify the different groups. 
            }
            \label{fig:medians}
\end{figure*}



\end{document}